# Bright intensity-squeezed quantum light from perovskite quantum dots at room temperature

Leon G. Feld[1,2], Viktoriia Morad[1,2], Maksym V. Kovalenko[1,2,*], Gabriele Rainò[1,2,*]

[1] Institute of Inorganic Chemistry, Department of Chemistry and Applied Biosciences, ETH Zürich, CH-8093 Zürich, Switzerland

[2] Laboratory for Thin Films and Photovoltaics, Empa – Swiss Federal Laboratories for Materials Science and Technology, CH-8600 Dübendorf, Switzerland

*Corresponding author. Email: mvkovalenko@ethz.ch, rainog@ethz.ch

**Abstract.**

**Light-based imaging or communication schemes are ultimately constrained by the stochastic nature of light, which exists in discrete units of energy known as photons. Fluctuations in detected photon numbers manifest as shot noise and represent the classical lower bound for intensity noise. This limit can be overcome by deterministic single-photon sources through the generation of a regular stream of individual photons,[1] exhibiting suppressed vacuum components and multi-photon states. However, such intensity-squeezed light is vulnerable towards photon losses, making its realization - particularly at room temperature - a formidable challenge.[2-5] Here, we employ single colloidal perovskite quantum dots (QDs) with pristine surface passivation, providing exceptional photostability. Exhibiting a bright triplet, these emitters deliver MHz antenna-free count rates, approaching the limit of commonly used single-photon detectors, and maintain a single-photon purity of ~90%. As a result, we detect sub-Poissonian intensity fluctuations during automatically identified high count-rate periods, matching the signal-to-noise ratio of the only prior room-temperature demonstration[5] an order of magnitude faster. After accounting for setup losses and guided by Monte Carlo simulations, we demonstrate 43% intensity squeezing in the QD emission, corresponding to more than a twofold reduction in intensity fluctuations compared to an ideal laser. This unprecedented achievement of reduced intensity noise from a bright and scalable room-temperature quantum light source opens new avenues for quantum microscopy, sensing, and communication.**

## Main Text.

Signals in optoelectronic devices are fundamentally conveyed by discrete quanta such as photons or electrons. Stochastic variations in the number of detected or transmitted carriers cause signal fluctuations, termed *shot noise*. Following Poissonian statistics, shot noise is characterized by a variance that equals the mean intensity and it presents a universal classical limit that defines the best possible measurement precision achievable without quantum correlations or other non-classical resources. Consequently, a long-sought approach to surpass the classical shot noise limit is to use quantum light sources, such as single-photon emitters. An ideal single-photon emitter could create a regular stream of single photons (Fig. 1a), with strongly suppressed vacuum components and multi-photon states. The resulting light exhibits intensity fluctuations below the classical shot noise limit, ideally approaching zero (Fig. 1b). This phenomenon is referred to as intensity squeezing, promising precision measurements alongside other quantum imaging and sensing techniques that leverage sub-Poissonian photon statistics.[6]

Such intensity-squeezed light requires single-photon sources with a high probability of emitting a photon, quantified by the photoluminescence quantum yield (PLQY). At the same time, multi-photon emission must be suppressed, which is measured as single-photon purity. When irradiated with a pulsed laser strong enough to create at least one excitation per pulse, an ideal single-photon source emits light pulses in a pure Fock state with photon number $N=1$. However, any optical loss introduces vacuum components ($N=0$) into the pulse train, increasing intensity noise and thereby compromising squeezing.

The stringent source requirements and the fragility of intensity-squeezed light complicate its realization, resulting in very few demonstrations. Following seminal work employing single atoms and resonance fluorescence,[1] intensity-squeezed light has been generated in solid state quantum emitters, e.g. exploiting epitaxially grown and cryogenically cooled semiconductor quantum dots (QDs) embedded in high quality-factor microcavities.[2-4] Cryogen-free operation of quantum light sources would be desired for spaceborne operation and for their use as in-situ probes, but room-temperature operation of such epitaxial QD sources is not feasible due to their weak carrier confinement. In contrast, photonic engineering around single matrix-embedded molecules delivered intensity-squeezing at room temperature.[5] Yet, to avoid losses associated with long-lived dark triplet states, photon count rates were limited to ~10 kHz.

Alternatively, chemically synthesized colloidal semiconductor nanocrystals - colloidal QDs - integrate large absorption cross-sections, typical of Wannier-Mott excitons, with pure room-temperature single-photon emission[7-9] and near-unity PLQYs.[10-14] Moreover, a versatile colloidal chemistry toolbox and excellent solution processibility make colloidal QDs ideally suited for device-integration[15,16] or as in-situ probes.[17-19] Crucially, colloidal lead halide perovskite QDs can exhibit bright triplet states,[20,21] which enables fast emission and potentially very high photon count rates. Yet, strong instabilities, including blinking, flickering, and photobleaching caused by photocharging events,[14,22-25] hinder the realization of intensity-squeezed quantum light emission from these novel semiconductor emitters.

Here, we address these instabilities and tap into recent improvements made to perovskite QDs.[12,26] We leverage defect-tolerant organic-inorganic $FAPbBr_3$ QDs with a robust surface passivation by lattice-matched, zwitterionic ligands to prepare high-quality single-photon sources. Under strong excitation, single QDs feature excellent photostability (blinking-free emission over an extended period), single-photon purity (~90%) and PLQY (up to 99%) which are required to squeeze the photon number distribution. Analysis of the noise in the detected PL from our single-photon sources reveals intensity squeezing $\sigma_{exp}/\sigma_{Poisson}$ to (91.5 ± 1.1)% of the shot noise limit, fully corroborated by Monte-Carlo simulations. By accounting for the experimental setup losses, we estimate 43% intensity squeezing in the QD emission. Paired with an algorithm to automatically reject blinking, the emitters demonstrate up to ~26 s of bright intensity-squeezed emission, during which they exceed the signal-to-noise ratio per unit time of existing room-temperature sources.[5] Consequently, we present bright and intensity-squeezed light from a single-photon source operated at room temperature and under non-resonant excitation.

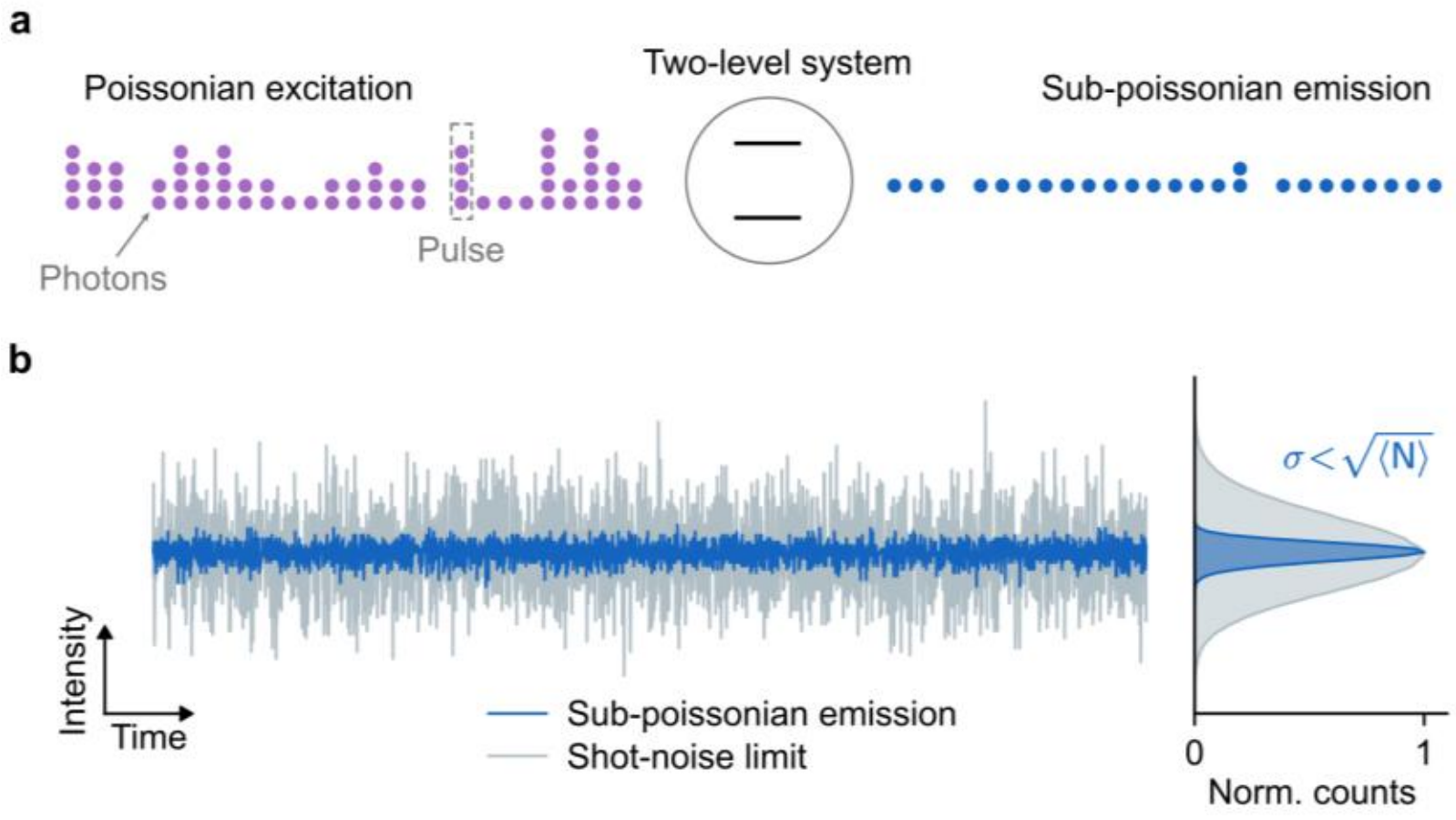

**Figure 1. Concept of intensity squeezing with single-photon emitters.** (**a**) A two-level system is a non-linear filter capable of transforming a Poissonian excitation into sub-Poissonian emission. (**b**) Simulated intensity trace (left) and histogram (right) of sub-Poissonian and shot-noise limited emission. The traces are intended as an educational representation and are only conceptually connected to the experimental and theoretical simulations presented below.

## Bright and Stable Perovskite Quantum Dots.

Since the first demonstrations of colloidal synthesis,[13] perovskite QDs have been developed into bright quantum emitters of coherent and indistinguishable photons at cryogenic temperatures[27-30] as well as single photons at room-temperature.[7-9,31,32] These achievements are a result of a scalable chemical synthesis providing high control over size and shape, an inherent defect-tolerance enabling unity PLQYs, and a bright triplet leading to fast radiative relaxation.[20] Moreover, these high-quality emitters exhibit a narrowband room-temperature emission that can be tuned from deep blue to near infrared,[13] while offering unmatched solution-processibility supporting a straightforward integration into optical resonators.[33-35]

Single-photon source applications of perovskite QDs critically require ligands that provide pristine and robust surface-passivation. The sample preparation involves the extreme dilution of the as-synthesized stock solutions by four to five orders of magnitude. Despite exhibiting a high PLQY and good photostability prior to dilution, the optical performance metrics can deteriorate at low QD concentrations due to the desorption of surface-capping ligands resulting in a disrupted electronic passivation and reduced chemical stability. Therefore, a decrease in ensemble PLQYs[12,36,37] and photostability at the single-particle level[12,38,39] upon dilution is correlated with the ligands’ surface affinity. Consequently, the decrease is most pronounced with traditional anionic or cation ligands, albeit also occurring with dicationic and zwitterionic ligands.[12,36-39]

To address these concerns, we synthesize organic-inorganic formamidinium lead bromide ($FAPbBr_3$) QDs capped by $C_8C_{12}PEA$ ligands (Fig. 2a) following a recently reported procedure (Supplementary Note 1).[12] The resulting ensemble of cuboidal QDs exhibits an average edge length of 10.3(1.0) nm (Supplementary Fig. 1) as well as a narrowband emission and broadband absorption, which are presented in Fig. 2a. The narrow size dispersion and the full width at half maximum of 89 meV, which is close to the single-particle PL linewidth (vide infra), attest a high uniformity and synthetic quality of the QD samples.

Contrary to other zwitterionic ligands, $C_8C_{12}PEA$ ligands feature a head group that is lattice-matched to $FAPbBr_3$, leading to an enhanced surface-binding affinity alongside a pristine electronic passivation.[12] The tail of $C_8C_{12}PEA$ is branched and apolar, chosen to provide a dense barrier against polar degradants (Fig. 2a). To confirm that the $C_8C_{12}PEA$ ligands allow retaining high-quality surface passivation during solution-processing of the QDs into single-photon sources, we performed ensemble PLQY measurements upon dilution down to single-dot concentrations (Fig. 2b). These yield near-unity PLQYs of $(101 \pm 5)\%$, $(103 \pm 5)\%$, and $(101 \pm 9)\%$, exceeding our previous report[12] due to a revised sample preparation strategy (Supplementary Note 2), confirming a pristine electronic passivation upon dilution, and promising high optical quality and photostability at the single-emitter level.

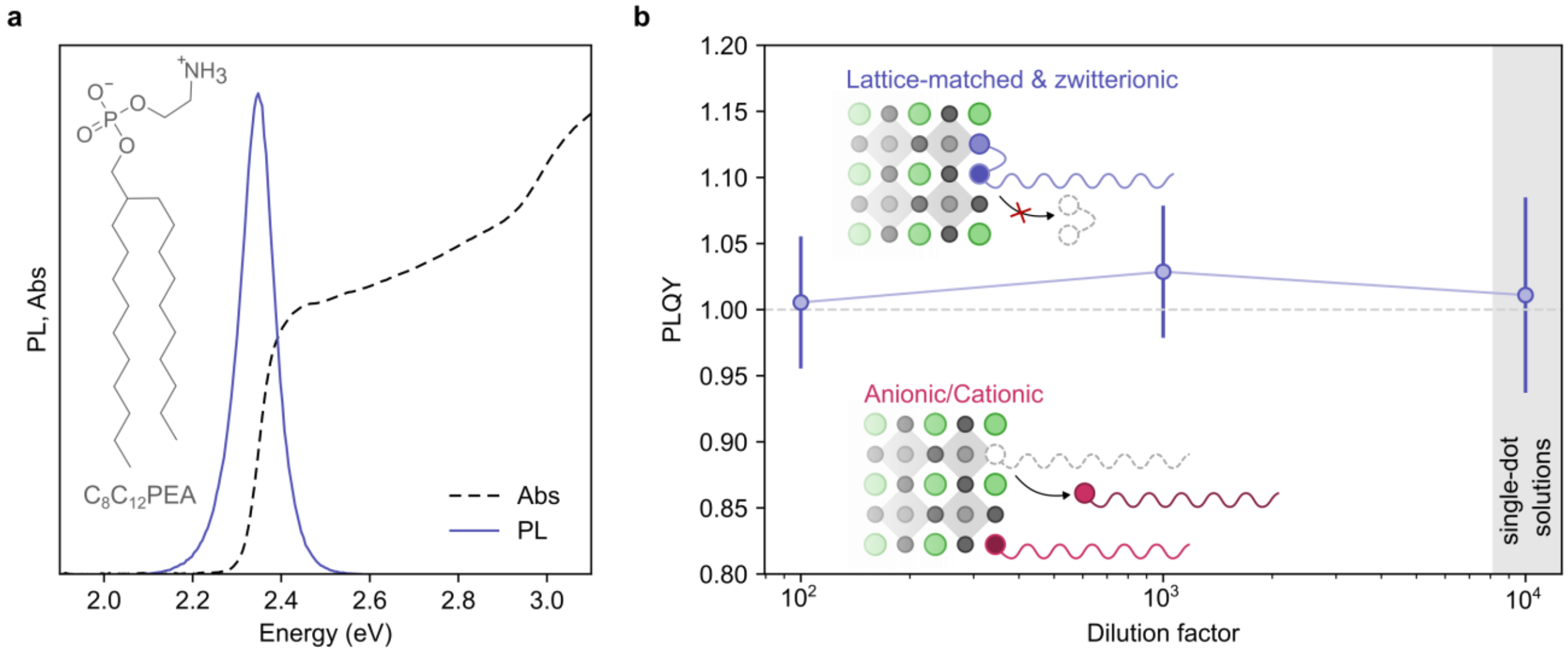

**Figure 2. High-quality $FAPbBr_3$ QDs surface-capped with $C_8C_{12}PEA$ ligands.** (**a**) Ensemble absorption and PL spectra displaying a PL peak maximum at 2.35 eV and inhomogeneous full width at half maximum of 89 meV. Inset: Lewis structure of the $C_8C_{12}PEA$ ligand. (**b**) Dilution dependence of the PLQY of the QDs capped with $C_8C_{12}PEA$. Inset: Scheme of the dilution-induced ligand desorption suppressed for $C_8C_{12}PEA$. Error bars represent the accuracy of the absolute quantum yield spectrometer (5 percentage points) and the statistical error (95% confidence interval).

## Single-photon Source Characteristics.

To obtain single-photon sources, $FAPbBr_3$ QDs were diluted and sparsely dispersed in a thin layer of polymer (polystyrene-*block*-poly(ethylene-*ran*-butylene)-*block*-polystyrene, SEBS; 35 nm thickness) on a precision cover glass by spin coating (Fig. 3a, Supplementary Note 3). The sample was then placed under nitrogen atmosphere which, alongside SEBS, suppresses (photo-)reactions of QDs with their environment to afford high photostability under strong irradiation.[40,41] We perform numerical simulations[42] of this source geometry to estimate the collection efficiency ($p_{col}$) with a 1.3 numerical aperture (NA) oil-immersion objective (Supplementary Note 3). We account for the unpolarized emission of perovskite QDs at room temperature by considering dipoles oriented parallel and perpendicular to the layers and obtain an averaged $p_{col}$ of 57% (Fig. 3b).

Proceeding in the characterization of our single-photon sources, we measure their PL under non-resonant, pulsed laser excitation (405 nm, 2.5 MHz repetition rate) in a µPL setup. The setup is equipped with a spectrometer and a Hanbury-Brown and Twiss (HBT) experiment, which consists of a 50/50 beamsplitter and two single-photon detectors (Fig. 3c). The green emitting single $FAPbBr_3$ QDs exhibit a characteristic narrowband room-temperature spectrum. A typical example with a full width at half maximum of 80 meV is displayed in Fig. 3d. Figure 3e shows the excitation power dependence of the detected single-particle PL counts, which characterizes the single-photon source’s photon count rate at the detectors. In the presented case, the single-photon source reaches >0.43 million counts per second, corresponding to the detection of >0.17 photons per excitation pulse. While such high-quality sources with near-unity PLQY emit one photon per pulse, losses occur throughout the experimental setup (in collection, setup transmission and detection). At an overall efficiency of 17% (Fig. 3c), this QD exhibits an estimated single-particle exciton QY of 98%, while the sample average is at 81(14)% (Supplementary Fig. 2, Supplementary Note 4). Due to the excellent electronic passivation indicated by ensemble-level PLQY measurements in the weak excitation regime, the dim charged state of the QD (grey datapoints) is strongly suppressed despite strong excitation favors Auger-Meitner ionization.

Despite their large size (10.3(1.0) nm), these $FAPbBr_3$ QDs emit quantum light with a single-photon purity of ~90%, attested by an anti-correlation at zero delay time between the two single-photon detectors in the HBT experiment: The second-order correlation function $g^2(\tau)$ of a representative $FAPbBr_3$ QD is displayed in Fig. 3f, revealing a single-photon purty of (89.8 ± 0.4)%, while he QD’s normalized $g^2(\tau)$ shows just minute bunching (Supplementary Fig. 3). The sample-averaged single-photon purity is (91.7 ± 1.3)% (Supplementary Fig. 4). We have previously linked the high single-photon purity in organic-inorganic perovskite quantum dots with phonon-induced dynamic disorder that confines the wavefunction[26] (Fig. 3f, inset). This mechanism permits leveraging a volumetrically increasing absorption cross-section and enhanced photostability at reduced surface-to-volume ratios in large $FAPbBr_3$ QDs without compromising the single-photon purity. Phonon-induced wavefunction localization is therefore another key factor that enables the sources to operate close to a pure $N=1$ Fock state.

## Digital Twin.

After experimentally characterizing the single-photon sources that we built from colloidal $FAPbBr_3$ QDs, we construct a digital twin of the source and set out for an in-depth analysis of the photon stream throughout the setup (Fig. 3c). Within a Monte-Carlo framework, we simulated the photon stream emitted by a QD, collected by the objective, and detected on the two detectors of the HBT experiment (Supplementary Note 3). To the model, source characteristics (measured single-photon purity, measured ensemble PLQY, simulated collection efficiency) and setup-specific photon losses (estimated transmission and detection efficiencies of 57.2% and 52%) are provided as input (Supplementary Note 5, Supplementary Tables 1 and 2). Given our setup and source characteristics, we simulate the detected photon stream while sweeping the excitation (excited state population) which represent the only free parameter of the digital twin. The resulting mean photon count rate $\langle N \rangle$ of this power sweep (Supplementary Fig. 5) is in excellent quantitative agreement with the measured excitation power dependence in Fig. 3e, validating the accuracy of the digital twin.

Progressing towards intensity squeezing, we also determine the noise level of the photon count rate $\sigma_{exp}(N)$, defined as the standard deviation of the photon count rate N. Intensity squeezing is identified by a smaller-than-unity ratio between the detected noise level $\sigma_{exp}$ and the shot-noise limit of $\sigma_{Poisson} = \langle N \rangle^{1/2}$. For the source characteristics in Fig. 3 and at a photon count rate of 0.17 photons per pulse, we simulate an intensity squeezing at the detectors of 92% (Supplementary Fig. 5,6). Additionally, the digital twin allows characterizing how particle-to-particle variations in PLQY (Supplementary Fig. 2) and single-photon purity (Supplementary Fig. 4) influence the achievable squeezing depth (Supplementary Figs. 7,8).

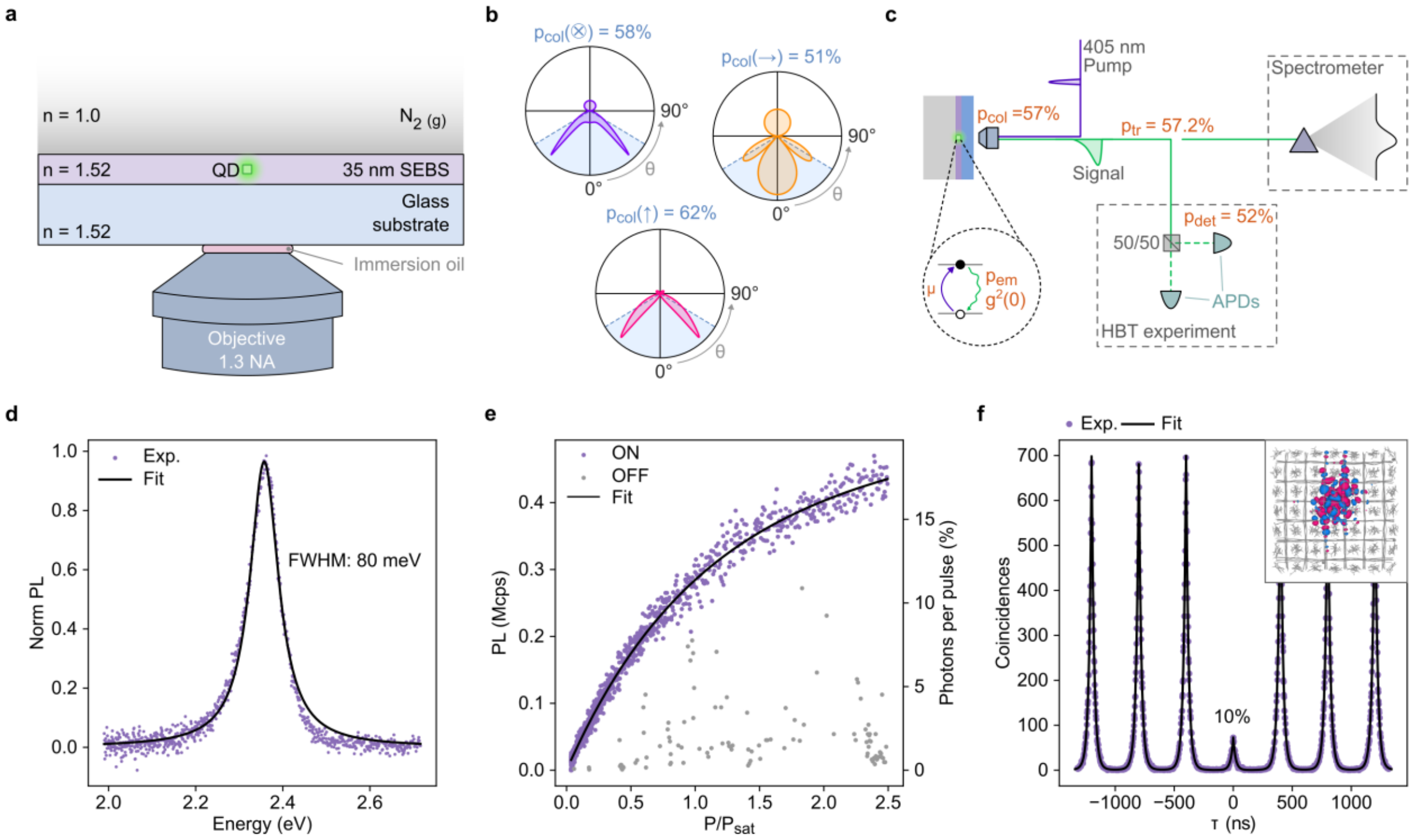

**Figure 3. $FAPbBr_3$ QDs as single-photon sources at room temperature.** (**a**) Source geometry and the refractive indices of the layers. (**b**) Numerical simulations of the far-field emission and collection efficiency of dipoles oriented parallel and perpendicular to the layers in **A**. (**c**) Optical setup and parameters considered in the Monte-Carlo simulations of the single-photon sources, which are colored in orange and correspond to the number of excitations ($\mu$), PLQY ($p_{em}$), single-photon purity ($g^2(0)$), collection efficiency ($p_{col}$), transmission efficiency ($p_{tr}$), beamsplitter (50/50), and detection efficiency ($p_{det}$). APDs are avalanche photodetectors for single photon counting. (**d**) PL spectrum of a single $C_8C_{12}PEA$-capped $FAPbBr_3$ QD with a PL peak maximum of 2.36 eV and a homogeneous width of 80 meV. (**e**) Power-dependence of the PL intensity in million counts per second (Mcps) of a $C_8C_{12}PEA$-capped $FAPbBr_3$ QD excited at a repetition rate of 2.5 MHz. A saturation model accounting for exciton and biexciton emission was fitted to the datapoints corresponding to the charge-neutral bright state (ON, purple), while datapoints corresponding to the charged dimmed state (OFF, grey) were excluded from the fit. This classification and fitting procedure are described in Supplementary Note 4 and Supplementary Fig. 9. (**f**) Second-order photon correlation function ($g^2(\tau)$) of a single $C_8C_{12}PEA$-capped $FAPbBr_3$ QD attesting a single-photon purity of $(89.8 \pm 0.4)\%$. No correction was applied, as the contribution from uncorrelated background photons was negligible due to the QDs’ high absorption cross section. Inset: Phonon-confined wavefunction in a $FAPbBr_3$ QD obtained by ab-initio molecular dynamic simulations.

## Intensity Squeezing at Room Temperature.

Encouraged by the predicted intensity squeezing, we turn to its experimental realization. To this end, we excite the QDs in their saturation regime and analyze the photon stream recorded on the detectors of the HBT experiment during time intervals that are free of intensity blinking. Due to a high photostability even under saturation conditions, we can obtain several such intervals suitable for evaluating the QDs’ potential for intensity squeezed emission. Figure 4a displays a PL intensity trace from a QD featuring a mean photon count rate of $\langle N \rangle = 22.42 \pm 0.08$ per time bin (0.05 ms). Obtained at a laser repetition rate of 2.5 MHz, this count rate translates into $0.1794 \pm 0.0006$ photons per pulse.

To visualize the noise level in the photon stream in Fig. 4b, we construct the corresponding intensity histogram and compare it to a Poisson distribution with the same mean value of detected photons $\langle N \rangle$ (Fig. 4b). Remarkably, the measured histogram is narrower than the Poisson distribution, signifying the detection of intensity-squeezed light from this room-temperature single-photon source. At a measured noise level of $\sigma_{exp} = 4.33 \pm 0.05$ photons per bin, compared to $\sigma_{Poisson} = 4.736 \pm 0.008$ photons per bin, the relative noise level $\sigma_{exp}/\sigma_{Poisson}$ is $(91.5 \pm 1.1)\%$ (Fig. 4c). This observation of sub-Poissonian noise, alternatively representable as a Mandel Q parameter of $-0.164 \pm 0.021$ (Supplementary Note 4),[1] is robust across bin width of up to ~5 ms (Supplementary Fig. 10). Moreover, the measured intensity squeezing is in excellent agreement with the digital twin prediction of 92% and with the theoretical estimate based on the QD’s single-photon purity (Supplementary Note 4).[43]

Using the insights provided by the single-photon source’s digital twin, we can correct the noise level for photon losses in collection, transmission and detection (Supplementary Fig. 6). We can thus estimate that the QD emission is intensity-squeezed to $\sigma_{\text{emittted}}/\sigma_{\text{Poisson}} = 43\%$ (Fig. 4c), which, after careful further design, could be exploited for quantum-enhanced intensity-based measurements (Supplementary Fig. 12).

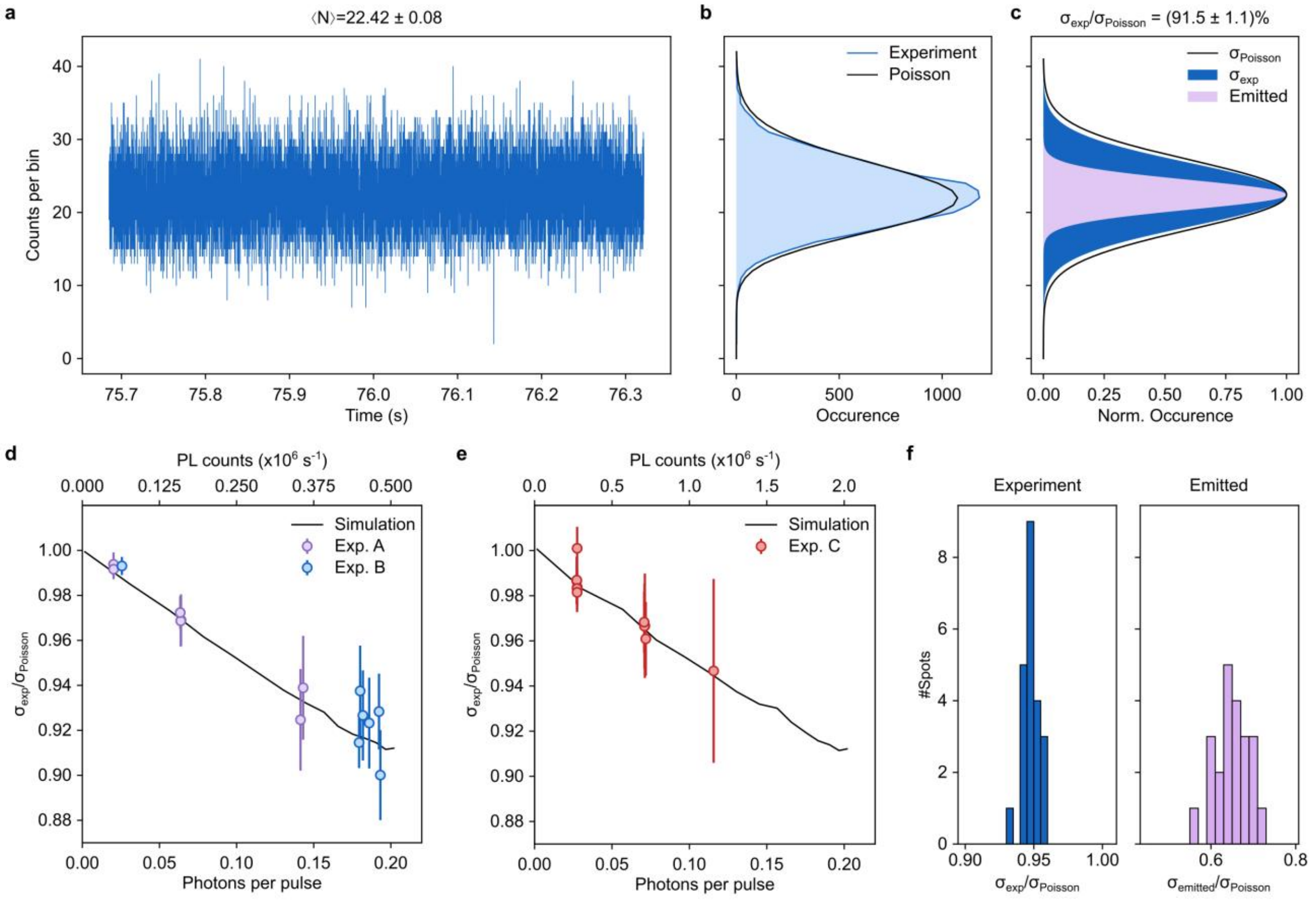

**Figure 4. Intensity squeezing in single $FAPbBr_3$ QDs at room-temperature.** (**a**) Representative intensity trace of a single QD at 2.5 MHz laser repetition rate and 0.05 ms binning. The mean intensity in the trace is $\langle N \rangle = 22.42 \pm 0.08$ counts per bin ($0.1794 \pm 0.0006$ photons per pulse). (**b**) Histogram of the measured intensities in a (blue) and a Poisson distribution with $\lambda = \langle N \rangle$ (black). (**c**) Normal distributions with widths equal to the standard deviation in **a** ($\sigma_{\text{exp}}$, blue) and shot noise limited emission ($\sigma_{\text{Poisson}} = \langle N \rangle^{1/2}$, black), as well as $\sigma_{\text{exp}}$ corrected for losses in collection, setup transmission, detection ($\sigma_{\text{emitted}}$, light purple). We obtained a relative noise level $\sigma_{\text{exp}}/\sigma_{\text{Poisson}}$ of $(91.5 \pm 1.1)\%$ for the data in **a**, and estimate a squeezing in the QD emission $\sigma_{\text{emitted}}/\sigma_{\text{Poisson}}$ of 43%. (**d**) Relative noise level $\sigma_{\text{exp}}/\sigma_{\text{Poisson}}$ as a function of the detected photons per pulse from two representative QDs obtained from power-dependent measurements at a repetition rate of 2.5 MHz. Error bars indicate 95% confidence intervals. (**e**) Data from similar measurements as in **d**, but for a repetition rate of 10 MHz. Error bars indicate 95% confidence intervals (**f**) Histogram of the relative noise level of >20 QDs at 0.12 photons per pulse as detected in our experiments (left) and after correction of the setup losses (emitted, right).

## Excitation Power Dependence.

To further characterize the intensity squeezing observed in our experiments, we measure the relative noise level of the detected PL intensity ($\sigma_{exp}/\sigma_{Poisson}$) as a function of the excitation density of the QD. Figure 4d displays the dependence of the relative noise level on the mean photons per pulse as a robust experimental proxy of excitation density. In this set of data, as well as further examples (Supplementary Fig. 13), we observe a clear correlation between intensity squeezing and the excitation density. This data is quantitatively corroborated by our Monte-Carlo simulations. Expectedly, squeezing vanishes at weak excitation: intensity squeezing is possible if the emitter is saturated, i.e. a single photon per each pulse, but a weaker excitation results in pulses lacking the excitation of the emitter and the resulting photon emission. Under weak excitation, the photon statistics emitted therefore follow the Poisson statistics of photoabsorption and, hence, noise levels approach the classical shot noise limit.

Data rates in communication, imaging speeds in microscopy and temporal resolutions in sensing are ultimately limited by count rates delivered by the light source. However, intensity-squeezed light by room-temperature sources was so far limited to ~10 kHz photon count rates.[5] We therefore capitalize on the fast radiative lifetime afforded by the fast radiative triplet relaxation and increase the laser repetition rate to 10 MHz. As shown in Fig. 4e, count rates on the detectors climb to over 1 MHz under these conditions. Substantiating the single-photon source’s quality and highlighting their potential to quantum-enhanced optical methods, this high-intensity photon stream remains intensity-squeezed.

Finally, validating the robustness of our observation, we aggregate the intensity squeezing measured from over 20 individual QDs. Figure 4f displays their relative noise level at a mean photon count rate of 0.12 photons per pulse, as well as the relative noise level projected for the emitted and collected light. At this relatively weak excitation, the setup-corrected emission is squeezed to (64.8 ± 1.6)% of the shot-noise limit, demonstrating the potential of this room temperature source. Such squeezing may be unlocked upon reducing all photon losses during collection, transmission and detection. Analyzing the noise of the detected photon stream requires sufficiently long periods that are free of intermittencies or photodegradation, which was the case for most QDs (~80%). A standard deviation of just 4 percentage points in the intensity squeezing of QDs that exhibit such periods attests a highly uniform PLQYs and single-photon purity, underlining the high control offered by the solution synthesis and processing of perovskite QDs. This uniformity and reproducibility of our observation is also apparent upon aggregating the power-dependent relative-noise of all QDs (Supplementary Fig. 14).

## Automatic segmentation.

So far, we have demonstrated the fundamental capability of colloidal QDs to emit room temperature intensity squeezed light on selected segments of their PL trace. Next, we set out to evaluate the overall performance of the sources accounting for the need to reject residual blinking. We implement an objective segmentation algorithm based on change point analysis and clustering and facilitated by the telegraphic character of PL blinking,[44] to identify long (>0.1 s) periods of emission from the bright neutral QD (details in Supplementary Note 4). For three QDs, representing high, medium and low photostability, this algorithm is applied to PL intensity traces (Extended Data Fig. 1, Supplementary Table 3). Long bright periods represent 43%, 22% and 12% of the analyzed period with average intensities of 0.3820 ± 0.0011 Mcps, 0.461 ± 0.004 Mcps, and 0.3505 ± 0.0020 Mcps. The product of two metrics, representing the effective count rates of the squeezed emission, is equal to 0.1645 ± 0.0005 Mcps, 0.1011 ± 0.0008 Mcps, and 0.04151 ± 0.00023 Mcps. Multiplied by their respective single-photon purity, we obtain squeezed single-photon generation efficiencies of (4.4 ± 2.3)%, (3.49 ± 0.05)%, and (1.53 ± 0.18)%. Importantly, while noise levels without automatic segmentation exceed the shot noise limit ($\sigma_{exp}/\sigma_{Poisson}$=158% to 222%), the identified periods are systematically squeezed with average intensity squeezing of (94.40 ± 0.23)%, (92.9 ± 0.4)%, and (94.5 ± 0.8)%. Therefore, cumulative squeezed periods of 26, 11 and 4 s are made available by the automatic segmentation, e.g. for quantum-enhanced measurements (Supplementary Fig. 12).

## Discussion.

In summary, we report intensity-squeezed quantum light from individual colloidal $FAPbBr_3$ QDs operated at room temperature, non-resonantly, and without optical antenna. Despite these unfavorable conditions, the single-photon sources constructed from the newly developed QDs with pristine surface-capping delivered the brightness, single-photon purity and photostability required for this demanding task. The demonstration of intensity squeezing at MHz count rates, approaching the saturation levels of commonly used single-photon detectors, is enabled by perovskite QDs lacking a dark triplet state, contrasting organic molecules in an optical antenna that represented the only intensity-squeezed room-temperature emitter before this work.[5] Therefore, the QD sources can yield a higher signal-to-noise ratio per measurement time despite their weaker squeezing ((91.5 ± 1.1)% vs. (60 ± 2)%) and residual blinking (Supplementary Note 6). This advantage can be extended by continuing the material platform’s track record of continuous improvements in photostability since their introduction (Supplementary Note 7). Moreover, photon count rates can and intensity squeezing can be improved along a clear path: First, collection, transmission and detection efficiencies can be enhanced in an optimized setup design[5] to reach an antenna-free squeezing to 70% and a threefold increase in count rates (Supplementary Fig. 15 and Supplementary Table 4). Second, facilitated by solution-processibility, colloidal QDs offer straight-forward integration with optical antennae to achieve the unity collection efficiencies needed to approach the intrinsic squeezing limit of 43%.[10,34,35,45-49]

These results position room-temperature squeezed colloidal QD sources as complementary to cryogenic, cavity-coupled epitaxial QD platforms which exhibit excellent squeezing depth and brightness.[3,4] While cryogenic systems are essential for photon indistinguishability in quantum computing, room-temperature single-photon sources target sub-Poissonian intensity statistics for sub-shot-noise spectroscopy, quantum key distribution, and super-resolution microscopy. Other ambient quantum emitters, including giant colloidal QDs and color centers in hBN, SiC, or diamond, can offer high photon purity, high brightness or suppressed blinking, but trade-offs such as lower single-photon purity,[50] microsecond shelving,[51] or slow intensity fluctuations[52] precluded so far the observation of sub-Poissonian intensity squeezing. Beyond performance, cryostat- and antenna-free operation enables deployment in weight- and power-constrained spaceborne payloads, integrated photonic circuits, and as local quantum probes in chemistry, material science, and biology, where squeezed intensity fluctuations mitigate phototoxicity. Crucial for the latter application, perovskite QDs’ can be employed in almost any environment[12] by exploiting their versatile colloidal chemistry toolbox while offering spectral tuneability across the visible and near infrared range unparalleled by existing sources of intensity-squeezed light. At long last, intensity squeezing joins photon anti-bunching[53] amongst textbook quantum optical phenomena observable at room-temperature with colloidal quantum dots.

## Methods.

*$FAPbBr_3$ QD synthesis.* We have employed a published room-temperature procedure for the synthesis of $FAPbBr_3$ QDs capped with $C_8C_{12}PEA$.[54] Full synthesis details and sample characterization are provided in Supplementary Notes 1 and 2.

*Ensemble PLQY measurements.* We diluted as synthesized QDs by factors of $10^2$, $10^3$ and $10^4$ using dry and filtered octane just in time for measurements. PLQY measurements were performed using the Quantaurus-QY spectrometer C11347-11 from Hamamatsu Photonics (~5 percentage points accuracy). Each measurement was repeated at least four times. Full details of the sample preparation, measurement, and analysis are provided in Supplementary Note 2.

*Single-particle PL spectroscopy.* Samples were prepared under nitrogen atmosphere using dry solvents. After dilution by several orders of magnitude in octane, QD solutions were diluted in a 1 mass% solution of SEBS in cyclohexane, followed by spin-coating onto clean precision cover glasses and encapsulation in an air-tight sample holder. Measurements were performed in a custom-built µPL setup. Single QDs were excited by pulsed 405 nm laser and their PL was monitored by a monochromator coupled to an EMCCD or by a Hanbury-Brown and Twiss setup for single-photon counting. Data analysis was performed with custom-built python codes. Further details on sample preparation, optical setup and data analysis (incl. sectioning) are provided in Supplementary Notes 3 and 4.

*Simulations of the single-photon source*. Collection efficiencies were simulated using the RETOP Matlab package published alongside ref [42]. A list of losses in the optical setup is provided in Supplementary Table 1,2. A digital twin of the experiment, tracking photogeneration in the source and optical losses throughout the setup, was constructed utilizing a Monte-Carlo framework. Further details of the simulation are provided in Supplementary Note 5.

## References.

## Acknowledgments.

We gratefully acknowledge R. Tao, C. Zhu, L. Ferraresi, O. Dressler and L. Fernandez for technical support. We thank W. Verheijen, M. Frimmer, and L. Novotny for helpful discussions. We acknowledge funding by the NCCR Catalysis (grant numbers 180544 and 225147), a National Centre of Competence in Research funded by the Swiss National Science Foundation, the Weizmann-ETH Zurich Bridge Program (MORE), and Air Force Office of Scientific Research under award number FA8655-24-1-7064.

## Declaration of the use of AI.

During the preparation of this work, the authors used GitHub Copilot to support coding and scripting, as well as Gemini and Grammarly to check and improve the grammar, spelling, and general readability of the manuscript. The authors reviewed and edited all content as needed, taking full responsibility for the content of the publication.

## Author contributions.

L.G.F. conducted and analyzed single-particle PL studies, under the supervision of G.R.. V.M. synthesized QD solutions under the supervision of M.V.K.. The manuscript was written by L.G.F. and G.R., with input from all authors. All authors discussed the results and commented on the manuscript.

**Competing interests.** The authors declare that there are no competing interests.

**Data and materials availability.** All data supporting the findings in this study is available in the main text, supplementary information, and through Zenodo (doi:10.5281/zenodo.17078600).

## Extended Data Figures.

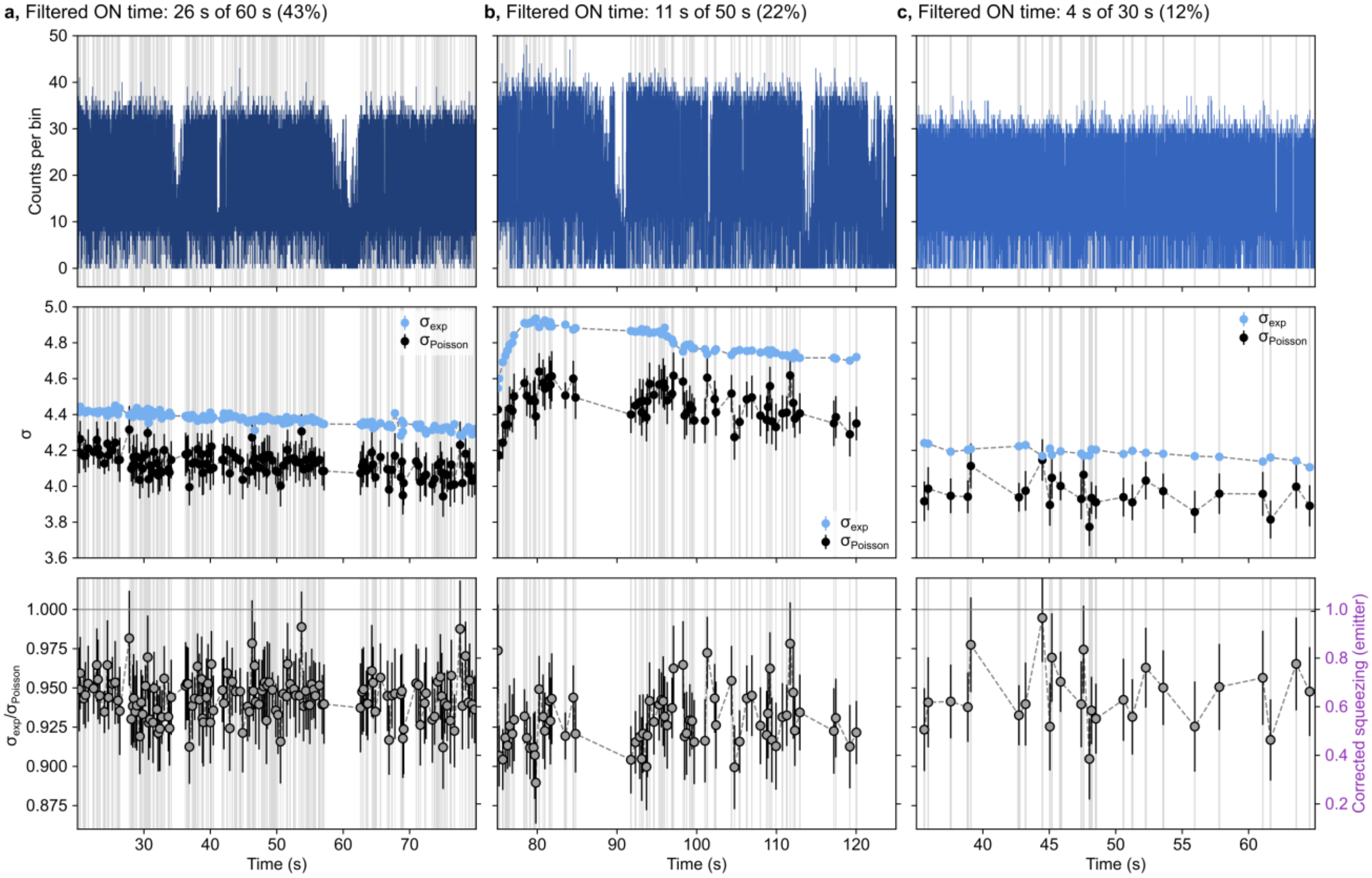

**Extended Data Figure 1. Automatic detection of long (>0.1 s) ON events for three QDs of different blinking characteristics (a-c)**. For each QD excited at 2.5 MHz, the top row shows intensity traces (0.05 ms bins), the measured standard deviation during ON period ($\sigma_{\text{exp}}$, blue points) and shot noise ($\sigma_{\text{Poisson}}$, black points; determined as the square root of the mean intensity) are shown in the middle row, and the measured intensity squeezing ($\sigma_{\text{exp}}/\sigma_{\text{Poisson}}$, left vertical axis) and corrected intensity squeezing of the QD (right vertical axis, purple) are shown in the bottom row.

Supplementary Information for

# Bright intensity-squeezed quantum light from perovskite quantum dots at room temperature

Leon G. Feld, Viktoriia Morad, Maksym V. Kovalenko*, Gabriele Rainò*

*Corresponding authors: mvkovalenko@ethz.ch, rainog@ethz.ch

## Content

## Supplementary Note 1. Precursor and quantum dot synthesis

*Reagents for $CsPbBr_3$ QD synthesis*. Formamidinium acetate, bis(2,4,4-trimethylpentyl)phosphinic acid (diisooctylphosphinic acid, DOPA; 90%, fluorochem), oleic acid (OA; 90%, Sigma-Aldrich), lead bromide ($PbBr_2$, 99.999%), trioctylphoshine oxide (TOPO; 90%, Strem), n-octane (>99%, for synthesis, Roth), n-hexane (>97%, HPLC, Merck/Sigma-Aldrich), ethylacetate (>99.7%, Merck/Sigma-Aldrich), acetonitrile (>99.9% HPLC LiChrosolv gradient grade, Merck/Sigma-Aldrich).

We have employed a room-temperature procedure for the synthesis of $FAPbBr_3$ QDs capped with $C_8C_{12}PEA$, reported elsewhere in detail.1,[2] In brief, FA-DOPA precursor (0.06M) was prepared by dissolving formamidinium acetate (63 mg, 0.6 mmol), DOPA (3 ml) and OA (2 ml) in n-octane (5 ml) at 120 °C. Pb-TOPO precursor (0.0365M) was prepared by dissolving $PbBr_2$ (367 mg, 1 mmol) and TOPO (2.15 g, 5 mmol) in n-octane (5 ml) at 120 °C. When all the salt dissolved, the solution was cooled to room temperature and diluted with n-hexane (20 ml).

To prepare ~10 nm $FAPbBr_3$ QDs, Pb-TOPO precursor (2 ml) was diluted with n-hexane (12 ml), and under vigorous stirring, FA-DOPA was swiftly injected (0.4 ml). The reaction was allowed to proceed for 15 seconds, after which the $C_8C_{12}PEA$ ligand (20 mg dissolved in 200 μL of 9:1 v:v chloroform/methanol) was injected. To purify the sample from unreacted precursors, QDs were precipitated with 2 eq. of antisolvent wash mixture (2:1 v:v ethylacetate/acetonitrile mixture). The precipitate was collected by centrifugation and redispersed in n-hexane (about 2 ml). Washing was repeated twice more with 1 eq. of antisolvent wash and finally redispersed in 2 ml of n-hexane.

## Supplementary Note 2. Ensemble Characterization

*Photoluminescence spectra* were acquired at ambient conditions in a commercial PL spectrometer (Picoquant, Fluotime 300) upon excitation with a 355 nm pulsed laser (Picoquant, 2.5 MHz repetition rate). PL peaks were fitted with a Lorentzian including a constant background to extract the PL center and peak width.

*Absorption spectra (UV-Vis)* were performed at ambient conditions. UV-Vis absorption spectra of colloidal QDs were collected using a Jasco V670 spectrometer in transmission mode.

*PLQY measurements* were conducted by diluting as synthesized QD batch by factors of $10^2$, $10^3$ and $10^4$ using dry and filtered octane (ACROS, 99.85% extra dry over mol. sieves) just in time for measurements in analogy to single-particle sample preparations. PLQY measurements were performed using the Quantaurus-QY spectrometer C11347-11 from Hamamatsu Photonics. All samples as well as a solvent reference were measured in the same 4 ml quartz tube at an excitation wavelength of 400 nm and measurements were performed from all four sides of the tube. Counts in the absorption (300 to 475 nm) and emission range (475 to 650 nm) were determined. After averaging the reference counts from solvent measurements, the PLQY for each dilution and side were determined as

$$PLQY = \frac{E - E_{solvent}}{A_{solvent} - A}$$

Here, E and A are the counts in the absorption and emission ranges. The PLQYs from four to eight measurements of the same sample were averaged to obtain the mean, while the error was obtained by taking the square root of the sum of the squared spectrometer accuracy and the squared 95% confidence interval (using the standard deviation of the repeated measurements).

*Transmission electron microscopy* images were recorded using a JEOL JEM-1400+ microscope operated at 120 kV. Images were processed by using ImageJ.

## Supplementary Note 3. Single-particle spectroscopy

*Sample preparations* were performed in nitrogen filled gloveboxes using anhydrous and filtered solvents. QD samples were diluted in three steps by four to five orders of magnitude using octane (ACROS, 99.85% extra dry over mol. sieves) or cyclohexane (ACROS, 99.5% extra dry over mol. sieves), right before spin-coating and just in time for measurements. The last dilution step was in a 1 mass% solution of Polystyrol-*block*-poly(ethylen-*ran*-butylen)-*block*-polystyrol (SEBS; ALDRICH, average $M_w \approx 1.18 \times 10^5$) in cyclohexane. The final solution was spin-coated (100 µL, 150 revolutions per second, 60 s) onto clean precision cover glasses (Thorlabs, 170 ± 5 µm thickness, Ø25 mm diameter) and the dried film was placed in a nitrogen filled sample holder.

*Setup.* We employed a custom-built µPL setup resembling an inverted epifluorescence microscope. A 405 nm pulsed excitation laser (PicoQuant, 1-10 MHz repetition rate, <50 ps pulse width, <100 $W/cm^2$) is focussed with an oil immersion objective ($1/e^2$ = 1 µm, 1.3 NA) onto the QD film, mounted on XYZ translational stages (SmarAct, <1 nm resolution). Collected by the same objective, the light emitted from single QDs is passed through a 90:10 beamsplitter as well as a long-pass filter (450 nm cut-on wavelengths). The filtered light is analyzed in a monochromator coupled to an EMCCD (Princeton Instruments, one frame per second) or, redirected by a flip mirror, in a Hanbury-Brown and Twiss (HBT) setup consisting of a 50:50 beam splitter, two avalanche photodiodes (APDs; Excelitas, 250 ps time resolution), a time-correlated single-photon counting module (PicoQuant, HydraHarp) and a short-pass filter (cut-off wavelength 650 nm) placed in front of one detector.

*Squeezing measurements*. Individual QDs were localized under moderate excitation power, followed by recording PL spectra. The PL was then sent to the HBT setup. While recorded photon arrival times, power was changed stepwise, typically in multiple steps to yield power dependencies, beginning at moderate excitation before driving QDs for tens of seconds, before reducing the power again. Measurements were typically performed for several minutes and some QDs were cycled several times. Finally, PL spectra were recorded to track photodegradation.

## Supplementary Note 4. Data analysis of single-particle spectroscopy

*Photoluminescence spectra* recorded by the EMCCD camera were read using the spe2py package (https://github.com/ashirsch/spe2py) and analysed in a custom-built python code. PL peaks were fitted with a Lorentzian including a constant background to extract PL center and peak width.

*Time-tagged data* from the Hanbury-Brown and Twiss experiment was processed in custom python codes.

*The second-order correlation function* $g^2(\tau)$ was constructed using the pycorrelate package (https://github.com/OpenSMFS/pycorrelate). The $g^2(\tau)$ was fitted with biexponential decays to account for the fast and slowly decaying components that are observed in perovskite QDs:

$$g^2(\tau) = \sum_{k=-n}^{n} A_k \left( \frac{1}{1+r} e^{-\left|\frac{\tau-\left(\frac{k}{f_{exc}}\right)}{\tau_A}\right|} + \left(1 - \frac{1}{1+r}\right) e^{-\left|\frac{\tau-\left(\frac{k}{f_{exc}}\right)}{\tau_B}\right|} \right)$$

Here, $n$ is the number of pulses fitted on both sides of the peak at $\tau = 0$ (usually $n$ is 3 or 4), $A_k$ are the amplitudes of the peaks, $f_{exc}$ is the pulse repetition rate of the excitation and $r$ defines the fraction of photons decaying with the lifetimes $\tau_A$ and $\tau_B$ respectively. The PL lifetime was determined as the 1/e lifetime of the fit. The second-order correlation function, alongside blinking traces and PL spectra were used to reject data recorded in spots that are likely to contain more than one QD. The inset in Fig. 3f, was extracted from an *ab initio* molecular dynamics trace as described in Ref. 3.

*Single-photon purity and the theoretical intensity squeezing.* In the weak excitation regime and in absence of bunching, the single-photon purity can be obtained as $1 - g^2(0)$ and, alongside the average number of photons per pulse $\langle N \rangle$, allows estimating the intensity squeezing $S$: [4]

$$S = \frac{\sigma}{\sigma_{Poisson}} = \sqrt{1 + \langle N \rangle (g^2(0) - 1)}$$

For the QD in Fig. 4a-c, this estimate yields a theoretical squeezing of (91.95 ± 0.11)% based on the QD’s $g^2(0)$ of 0.138 ± 0.011.

*Power dependent PL counts* were obtained by simultaneously measuring the photon counts in the HBT experiment and the power reflected of a glass plate in the excitation path. Photon arrivals were binned (1 ms) and classified as ON or OFF, representing the neutral bright state and the charged dimmed state of the QD, using a threshold that lies 20 kcps below the median filtered (1 second window) intensity trace (Supplementary Fig. 9). The datapoints representing the ON state were fitted by a saturation model:

$$I(P) = a_0 * \left(1 - \exp\left(-\frac{P}{P_{sat}}\right)\right) + \frac{a_1 P}{P_{sat}}$$

Here, $P_{sat}$ is the characteristic saturation power, $a_0$ the saturated exciton count rate, and $a_1$ is the biexciton scaling factor. As the power read of our power meter corresponds to the light reflected off a glass window in the excitation path (and not the effective laser power at the sample), we have normalized the x-axis in Fig. 3e to the fitted $P_{sat}$. For the power sweep in Fig. 3e, we obtained $a_0 = 416(15)\ \text{kcps}$, $a_1 = 21(4)\ \text{kcps}$, and $P_{sat} = 122(4)\ \text{nW}$. To estimate single-particle PLQYs (Supplementary Fig. 2), the fitted $a_0$ was divided by the laser repetition rate and the total setup efficiency (Supplementary Table 1).

*Noise analysis* was performed on photon counts arriving during periods free of blinking events. The photon arrival times were first binned at a bin width of 0.05 ms, which is sufficiently short to resolve blinking and sufficiently large to ensure that the intensity distribution can be analyzed by a normal distribution. From the intensity trace, the mean counts per bin $\langle N \rangle$ as well as the standard deviation $\sigma_{exp}$ were estimated, and squeezing was then determined as:

$$S_{exp} = \frac{\sigma_{exp}}{\sigma_{Poisson}} = \frac{\sigma_{exp}}{\sqrt{\langle N \rangle}}$$

The 95% confidence interval was estimated using error propagation and assuming a normal distribution as

$$CI = 1.96 \sqrt{\frac{\sigma_{exp}^4}{4 \langle N \rangle^3 n} + \frac{\sigma_{exp}^2}{\langle N \rangle 2n}}$$

Where $n$ is the number of time bins averaged to determine $S$. Within intermittency-free periods, this analysis is independent from bin width up to 5 ms bin width (Supplementary Fig. 10). The relative noise at 0.12 photons per pulse (Fig. 4f) was estimated by fitting the power dependence of with a linear model.

Alternatively, the squeezing can be represented by the Mandel parameter:

$$Q = \frac{\langle(\Delta N)^2\rangle - \langle N\rangle}{\langle N\rangle}$$

*Automatic segmentation* to identify long (>0.1 s) bright events in QD emission was performed on intensity traces using change-point analysis and k-means clustering. Photon arrival times were binned into intensity traces at a bin width of 0.05 ms. Significant intensity transitions were detected by recursively partitioning the intensity trace using a generalized Poisson log-likelihood ratio test. At each step, optimal candidate change points were identified by maximizing the segment log-likelihood gain subject to a minimum segment constraint (set to 1 bin). Splits exceeding a critical log-likelihood gain threshold (set to 2) were accepted iteratively. For each identified segment, the photon counts were clustered into dim and bright states using a two-means clustering algorithm to determine an intensity threshold, conservatively placed halfway between the cluster centroids. Segments exceeding this threshold and outlasting a minimum duration of 0.1 seconds were selected as long bright events for further analysis of noise, brightness and photostability (Supplementary Table 3).

## Supplementary Note 5. Simulating the single-photon source

*Collection, transmission and detection efficiency.* Simulations of the collection efficiency (Fig. 3b) for the planar structure in Fig. 3a (SEBS thickness determined by AFM) were performed using the RETOP Matlab package published alongside reference.[5] To describe losses in transmission, we estimated the efficiency of our optical components, which are listed alongside their source in Supplementary Table 1. We further used a detection efficiency of 52% for the APDs. The overall efficiency of 17% provides the baseline for estimating the single-particle PLQY (Supplementary Fig. 2).

*Digital Twin.* PL intensity, single-photon purity and intensity squeezing were simulated in a custom python code utilizing a Monte Carlo approach. To model the absorption of the QD, a random number of excitations was sampled for each excitation pulse from a Poisson distribution at a given mean excitation. For example, an excitation of three corresponds to an exciton, a biexciton and a triexciton which may recombine radiatively or non-radiatively.

Except for the mean excitation, which was varied to obtain a power dependence, all parameters are fixed (Supplementary Table 2), i.e. the digital twin does not represent a fitting procedure. Parameters for the comparison of our source to the source by Chu et al[6] in an identical setup are listed in Supplementary Table 5.

To account for the intrinsic non-radiative quenching of (multi-)excitations, (multi-)excitons were quenched by random sampling according to their quantum yields. Based on ensemble PLQY measurements, we used an exciton QY of 100%, based on the measured $g^2(0)$ we used a biexciton QY of 10% (following the relationship of $g^2(0) = XQY/BXQY$) and estimated a multiexciton quantum yields of 5%. The residual excitations were then considered radiative, yielding an emitted photon stream. We consecutively accounted for losses in collection and transmission to the beamsplitter by randomly sampling collected and transmitted photons according to the collection and transmission probabilities determined above. To simulate the 50:50 beamsplitter of Hanbury Brown and Twiss experiment, photons were split via random sampling onto the two arms at equal probability. For each arm, detected photons were randomly sampled from the photon stream according to the detector efficiency. Squeezing metrics from the simulations are reported as “two detectors”, accounting for pile-up of multiple photons in the same detector arm, and as “infinite detectors”, representing fully resolved multiphoton events. At each mean excitation (laser power), we simulated a total of $10^9$ pulses. Representing the binning of 0.05 ms for a 2.5 MHz or 10 MHz excitation, 125 or 500 consecutive pulses were binned to obtain intensity traces. The noise of the obtained traces was analyzed by determining its standard deviation and mean number of photons per time bin, in analogy to the real experiment.

To evaluate how uncertainties in input parameters propagate through the simulation, we evaluated the simulated count rates and squeezing ($\sigma_{\text{sim}}/\sigma_{\text{Poisson}}$) while varying the single-photon purity (Supplementary Fig. 8) and the PLQY (Supplementary Fig. 7). The latter also represents variations in collection, transmission, and detection efficiencies.

## Supplementary Note 6. Signal-to-noise ratios, squeezing, and count rates

The performance of an intensity-squeezed single-photon source in quantum-enhanced experiments ultimately depends on both the squeezing level ($S = \sigma/\sigma_{Poisson} = \sigma/\sqrt{\langle N \rangle}$) and the photon count rate $R$, which both affect the signal-to-noise ratio (SNR). Commonly defined as $SNR = \frac{\text{signal}}{\sigma}$, the SNR in shot-noise-limited measurements scales with the number of detected photons $N$:

$$SNR \propto \frac{N}{\sigma} = \frac{N}{S\sqrt{N}} = \frac{\sqrt{N}}{S} = \frac{\sqrt{Rt}}{S}$$

Since $N = Rt$, where $R$ is the count rate and $t$ the integration time, integration time required to reach a target SNR scales as $t \propto \frac{S^2}{R}$.

Using the values in Supplementary Table 4, the ratio of integration times required to achieve equivalent statistical precision is between the presented QD sources and the only other room temperature demonstration[6] is:

$$\frac{t_{Ref.5}}{t_{our}} = \left(\frac{S_{Ref.5}^2}{S_{our}^2}\right) \times \left(\frac{R_{our}}{R_{Ref.5}}\right) \approx 15.8$$

This shows that a high photon flux compensates for a reduced squeezing factor, resulting in significantly shorter acquisition times for equivalent measurement precision. Considering blinking and how it decreases the effective count rate, i.e. the product of duty cycle and count rate in the bright state (Supplementary Table 3), advantages in measurement speed are retained, with advantages by factors of 5.5, 3.5, and 1.4 for the three QDs in Extended Data Fig. 1.

**Supplementary Note 7.** Review of recent advances in perovskite QD photostability.

Perovskite QDs have seen significant improvements in photostability since their first single-particle PL reports.[7-9] Below, we provide a brief overview of advances in several aspects of single-QD sample preparation.

*Ligand.* The quality with which QD surfaces are passivated by ligands determines their photostability. Ligands can ensure the electronic surface passivation and isolate the QD from degradants in their matrix. Initially, perovskite QDs were synthesized with oleylamine/oleic acid ligands,[10] but studies have early on revealed their dynamic ligand binding equilibria.[11] To enhance ligands’ surface affinity, zwitterionic ligands were introduced.[12,13] Zwitterionic ligands feature slower bind equilibria and equilibria that strongly tilt towards the surface-bound state,[14,15] leading to the suppression of ligands detachment during dilution and improved single-particle photostability.[16,17] The phosphoethanolamine head group employed in this work represents the latest iteration of zwitterionic ligands, featuring a lattice-matched headgroup to maximize ligand coverage and surface affinity.[1] With the ability to quickly evaluate dilution-induced degradation through ensemble PLQY measurements,[1,18] ligands are now being systematically optimized for single-QD applications.[19]

*Matrix.* Perovskite QDs are sensitive to water and oxygen.[20,21] Photodegradation can be slowed by embedding QDs in a polymer matrix[22] and placing them under inert atmosphere in closed sample holders.[21] To improve surface passivation, QDs can be spin-coated onto a matrix of phenylethylammonium ligands.[23]

*Dilution.* During dilution, there are two potential sources of degradation: ligand detachment and water-induced degradation. The loss of ligands can be primarily suppressed by employing strongly bound ligands (discussed above), by minimizing the sample preparation time, and tuning spin-coating procedures to minimize dilution. Exclusion of water is achieved by employing dry non-polar solvents during dilution, ideally alkanes.

**Supplementary Table 1.** Estimation of overall system efficiency.

| **Setup Transmission: 57.2% (conservative estimate)** | |
| --- | --- |
| Objective (Olympus) | 93% |
| Mirror #1 (Thorlabs) | 98% |
| 90:10 beamsplitter (Thorlabs) | 85% |
| 450 nm long pass filter (Thorlabs) | 95% |
| Mirror #2 (Thorlabs) | 98% |
| Lense (Thorlabs) | 95% |
| 50:50 beamsplitter (Thorlabs) | 98% |
| 650 nm short pass filter (in one HBT arm, Thorlabs) | 95% |
| **Detector efficiency: 52% (Excelitas)** | |
| **Collection efficiency: 57% (Simulations)** | |
| ***Total efficiency: 17%*** | |

**Supplementary Table 2.** Input parameters for digital twin.

| **Parameter** | |
| --- | --- |
| PLQY = exciton QY | 1 (measurements) |
| $g^2(0)$ (biexciton QY: $g^2(0) \times$ PLQY) | 0.1 (measurement) |
| Multiexciton QY | 0.05 x PLQY |
| Collection efficiency | 0.57 (simulation) |
| Setup transmission | 0.572 * |
| Detection efficiency | 0.52 (manufacturer) |

* see Supplementary Table 1.

**Supplementary Table 3.** Performance metrics with and without automatic sectioning to extract long (>0.1 s) bright periods (Extended Data Fig. 1).

| **Metric** | **a, High photostability** | **b, medium photostability** | **c. low photostability** |
| --- | --- | --- | --- |
| *Without segmentation* | | | |
| Mean count rate | 327.90 ± 0.23 kcps | 342.0 ± 0.4 kcps | 291.0 ± 0.4 kcps |
| Relative noise (squeezing) | (157.96 ± 0.21)% | (221.9 ± 0.3)% | (183.7 ± 0.3)% |
| *Segmentation* | | | |
| Duty cycle | 43% | 22% | 12 % |
| Average duration of bright segments | 0.19 s | 0.16 s | 0.14 s |
| Average count rate of bright segments | 382.0 ± 1.1 kcps | 461 ± 4 kcps | 350.5 ± 2.0 kcps |
| Effective count rate (product of duty cycle and average count rate of bright segments) | 164.5 ± 0.5 kcps | 101.1 ± 0.8 kcps | 41.51 ± 0.23 kcps |
| Average intensity squeezing | (94.40 ± 0.23)% | (92.9 ± 0.4)% | (94.5 ± 0.8)% |
| Total duration of squeezed emission | 25.9 s | 11.0 s | 3.6 s |
| Effective single photon generation rate (product of effective count rate and single-photon purity) | (4.4 ± 2.3)% | (3.49 ± 0.05)% | (1.53 ± 0.18)% |

**Supplementary Table 4.** Comparison of the source described by Chu et al.[6], our source and the digital implementation of bare perovskite QDs in the setup employed by Chu et al.

| **Operational Parameter** | **Chu et al. [6]** | **This work** (bare $CsPbBr_3$ QDs) | **Simulation** (Supplementary Fig. 4, Supplementary Table 5) |
| --- | --- | --- | --- |
| **Emitter** | Single Terrylene molecule in crystal | Single $CsPbBr_3$ QD | Single $CsPbBr_3$ QD |
| **Photonic architecture** | Planar microcavity/antenna | None | None |
| **Photon count rate** | 12 kHz | 440 kHz | >1.2 MHz |
| **Squeezing level** | (60 ± 2)% | (91.5 ± 1.1)% | 70% |
| **($\sigma_{exp}/\sigma_{Poisson}$)** | | | |
| **Time to acquire equivalent SNR** | 10 s (baseline) | ~ 0.6 s | ~0.12 s |

**Supplementary Table 5.** Input parameters for the digital twin for the setup described in Chu et al. Nat. Photon. 2017, 11, 58–62 (Ref. 6).

| Parameter | Source and setup from Ref. 6 | Our source in setup from Ref. 6 |
|---|---|---|
| PLQY = exciton QY | 0.95 | 1 |
| $g^2(0)$ (biexciton QY: $g^2(0)$ × PLQY) | 0.1425 | 0.1 |
| Multiexciton QY | 0 (our assumption) | 0.05 x PLQY |
| Collection efficiency | 0.99 | 0.7 (our source geometry, 1.42 NA objective) |
| Setup transmission | 0.855 | 0.855 |
| Detection efficiency | 0.8 | 0.8 |

**Supplementary Table 6.** Comparison of single-photon sources selected for their capability of emitting intensity-squeezed light or for their operation at room temperature.

| Source | Reference | Temperature | Photon count rate | Overall efficiency (photons per pulse) | Squeezing | Antenna or micro-cavity? |
|---|---|---|---|---|---|---|
| Epitaxial QDs | Nat. Photon. 19, 387–391 (2025) | 4 K | **15 MHz** | **0.7** | 0.65(2) | Yes |
| Doped organic crystals | Nat. Photon. 11, 58–62 (2017) | **RT** | 12 kHz (4.1 MHz) | 0.68 | **0.60 ± 0.02** | Yes |
| Perovskite QDs | This work. | **RT** | 0.44 MHz (1.2 MHz) | 0.18 | 0.915 ± 0.012 | **No** |
| Defect in hBN | Nat. Commun. 8, 705, (2017) | **RT** | 7 MHz *CW excitation* | - | - | **No** |
| Defect in diamond | ACS Nano 19, 19310– | **RT** | 100 MHz *CW excitation* | - | - | Yes |
| | 19317 (2025) | | | | | |
| Defect in SiC | Nat Commun 9, 4106 (2018) | **RT** | 1.4 MHz *CW excitation* | - | - | **No** |

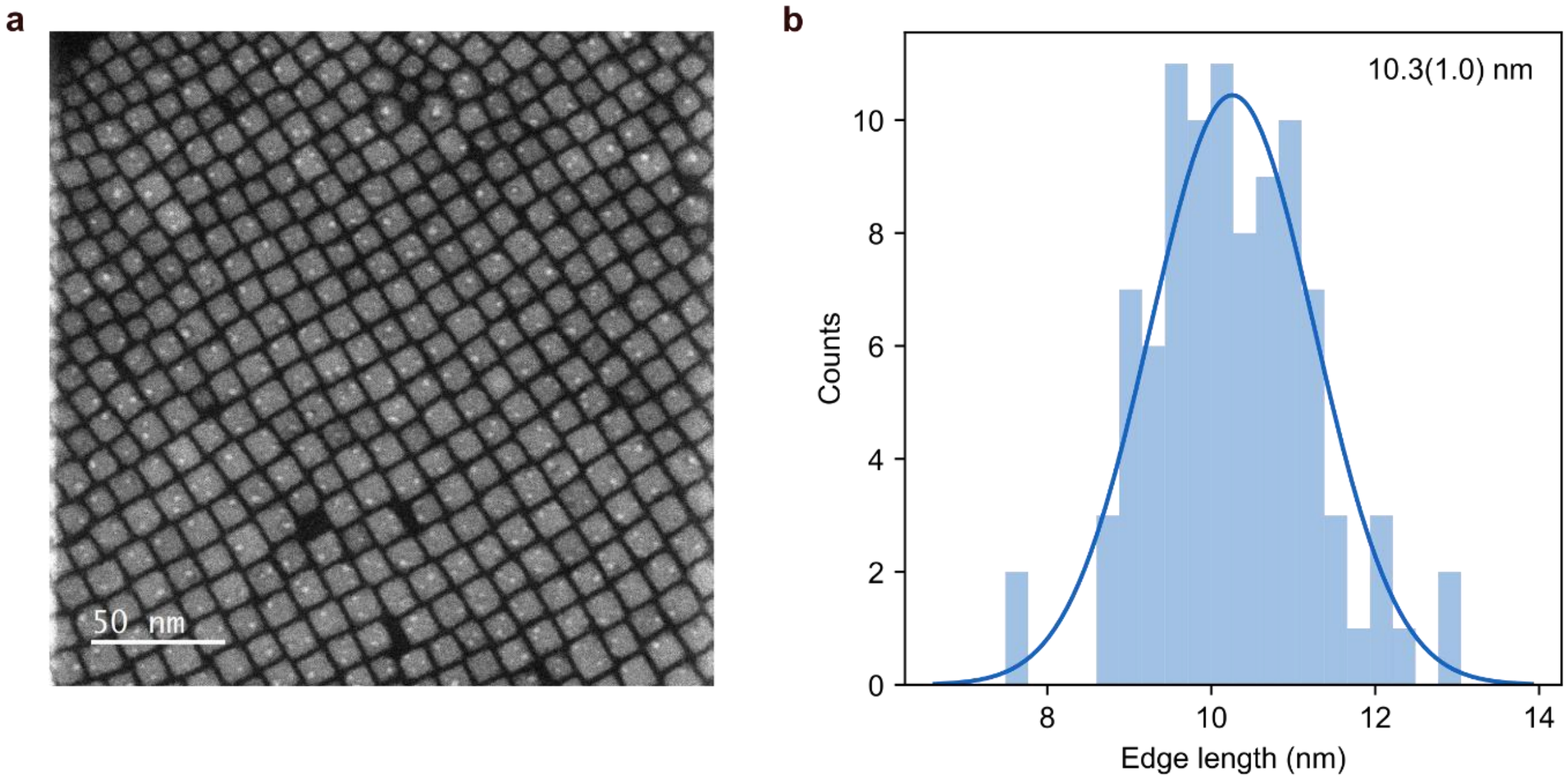

**Supplementary Figure 1.** Transmission electron microscopy (TEM) characterization of $C_8C_{12}$PEA-capped $FAPbBr_3$ QDs. (**a**) A representative TEM image. (**b**) Edge lengths extracted from the TEM image.

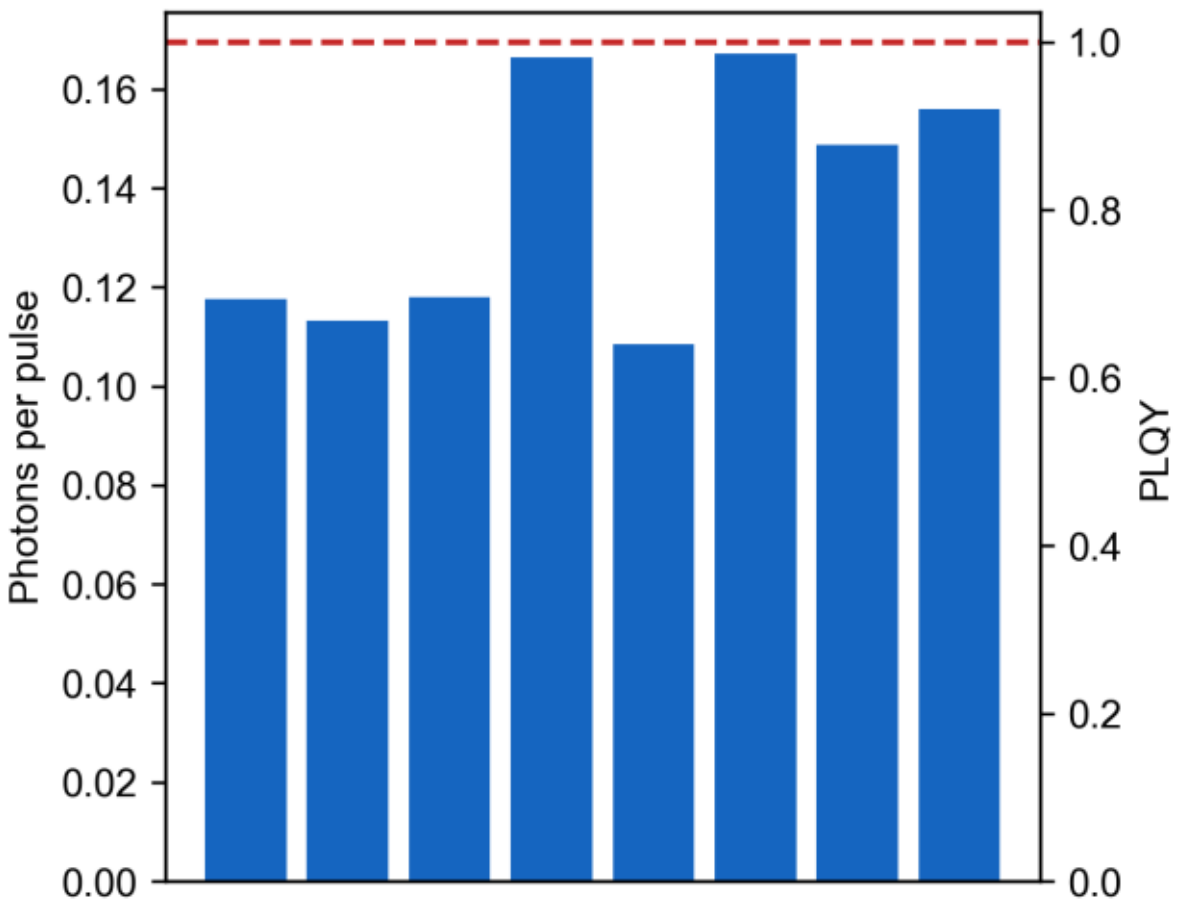

**Supplementary Figure 2.** Estimated exciton quantum yield (XQY) for single perovskite QDs. The saturated exciton count rates were estimated by fitting PL saturation measurements. The dashed line indicates our nominal system efficiency, accounting for collection efficiency, setup transmission, and detection efficiency. XQYs range from 64% to 99%, with 3 of 8 XQYs above 90% and a mean of 81(14)%.

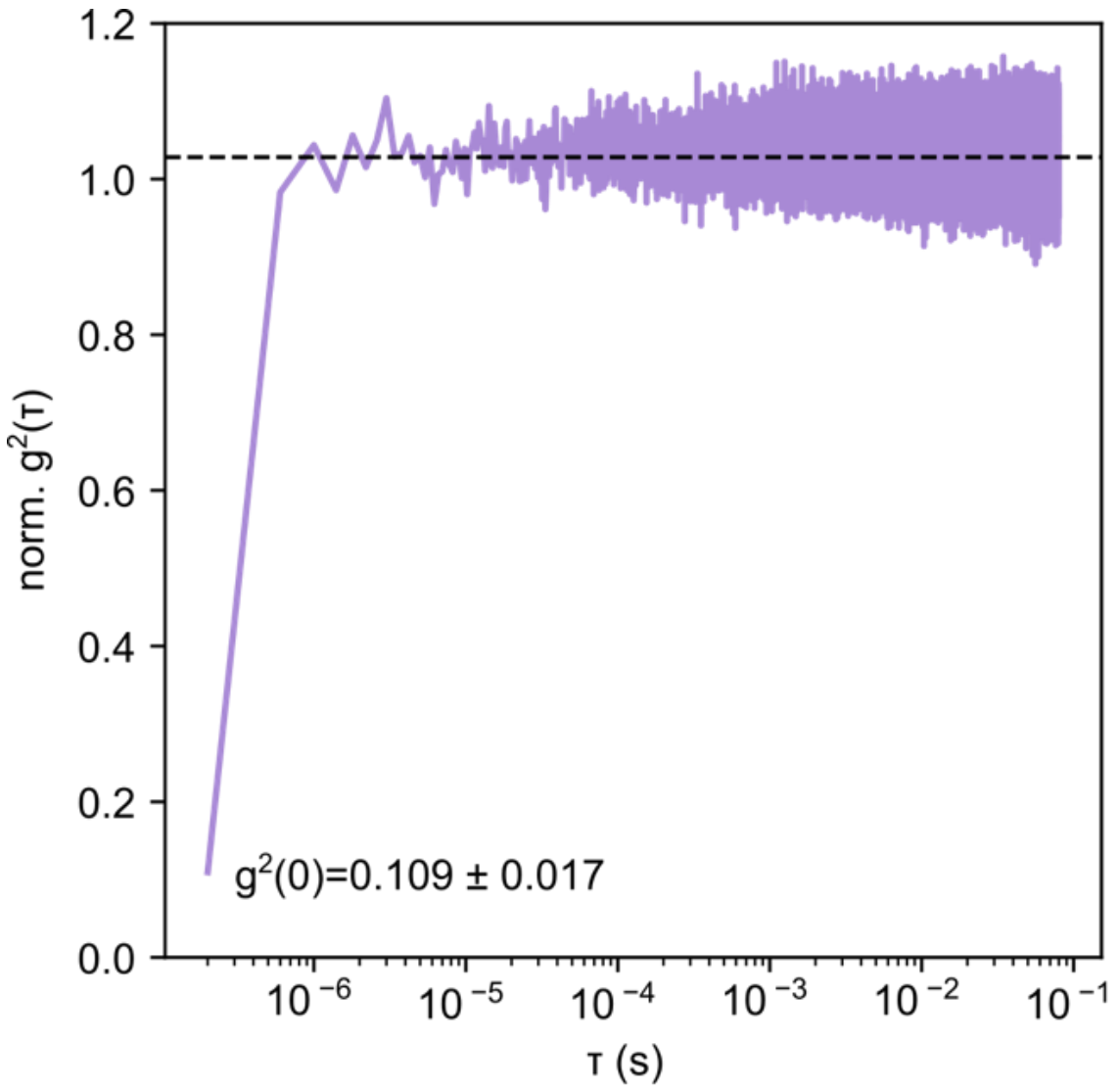

**Supplementary Figure 3.** Normalized second-order correlation-function $g^2(\tau)$ of the QD displayed in Fig. 3d-f. Each datapoint corresponds to a 400 ns bin, i.e. integrations across one pulse, and the first datapoint corresponds to the $g^2(0)$. The first 20 “side-peaks” exhibit a minute bunching of $1.028 \pm 0.014$ (dashed line).

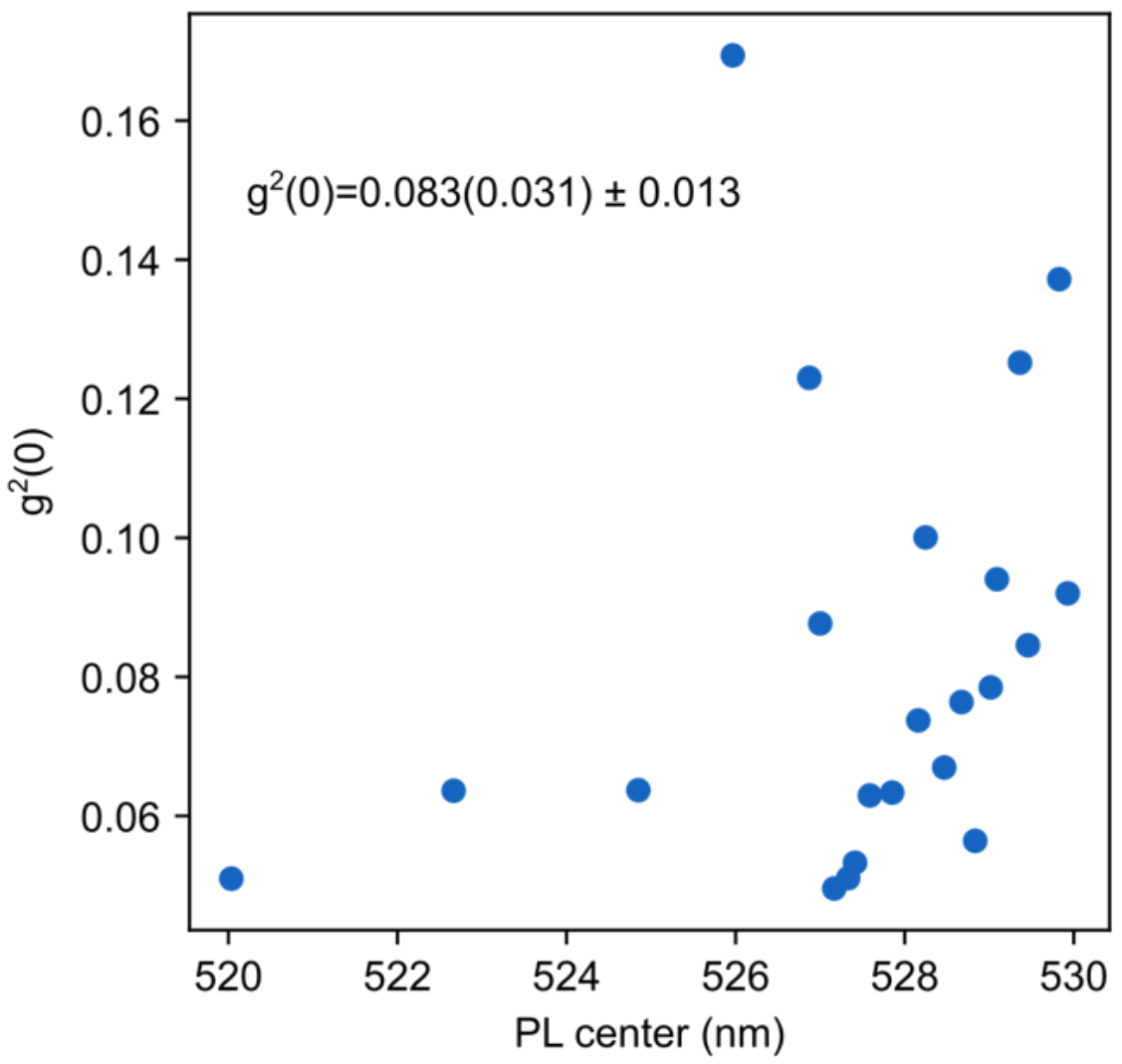

**Supplementary Figure 4.** Statistics over the $g^2(0)$ values, based on fitting the unnormalized $g^2(\tau)$, from the QD sample studied in the manuscript. The average $g^2(0)$ is $(8.3 \pm 1.3)\%$ with a standard deviation of 3.1%-points.

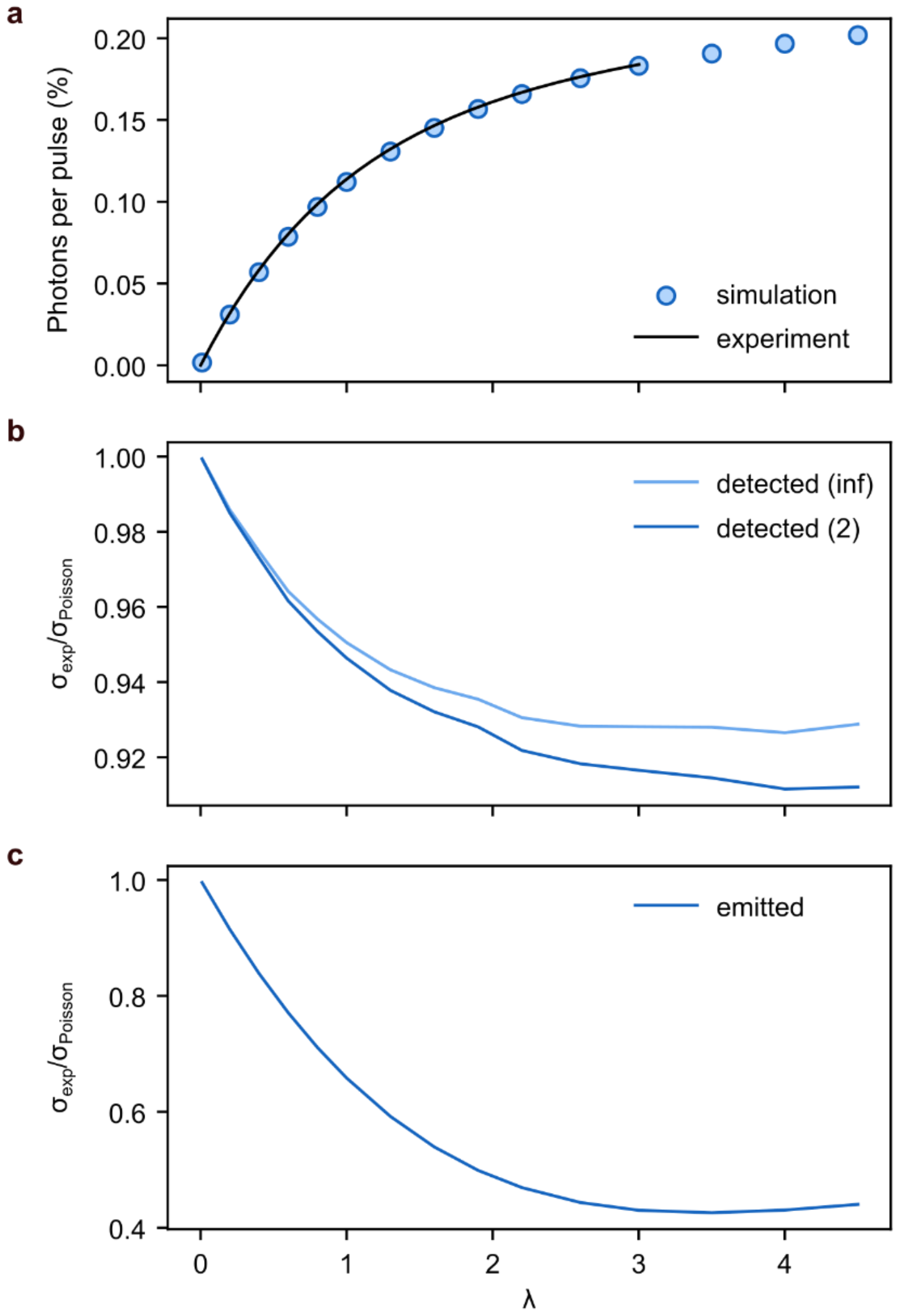

**Supplementary Figure 5.** Simulations of the single-photon source using the digital twin. (**a**) Simulated excitation-dependent ($\lambda$) photon counts and comparison to the experimental power dependence. (**b**) Intensity squeezing in the detected photon stream as a function of excitation $\lambda$ simulated for the cases of two detectors (Hanbury-Brown and Twiss experiment). (**c**) Simulated intensity squeezing in the emitted photon stream as a function of excitation. In **b** and **c**, underlying intensity traces employed unitless time bins spanning 125 pulses, corresponding to a binwidth of 0.05 ms at 2.5 MHz laser repetition rate in the experiment.

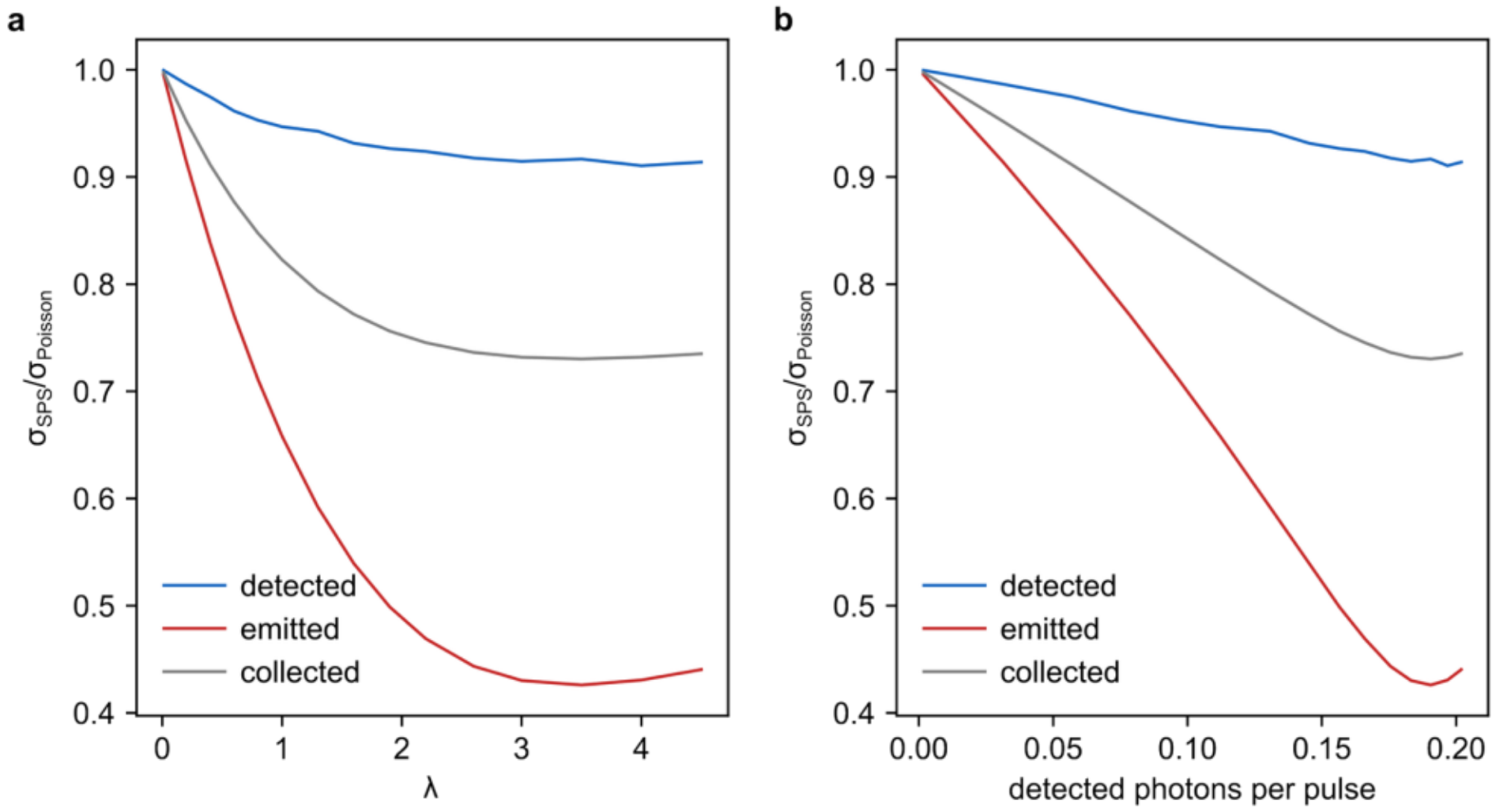

**Supplementary Figure 6.** Intensity squeezing in the simulated photon streams that are emitted, collected and detected as a function of excitation (**a**) and detected photons per pulse (**b**). At a detected squeezing of 92%, the emitted and collected squeezing are 46% and 74%.

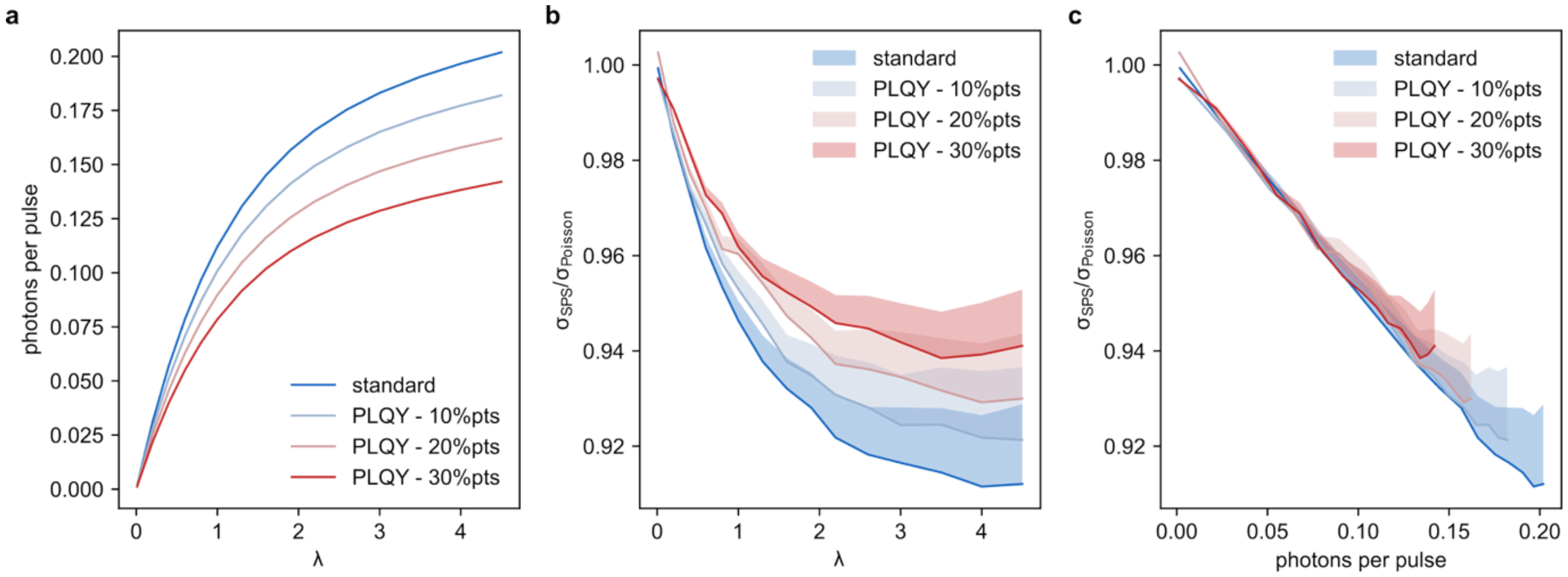

**Supplementary Figure 7.** Monte Carlo simulations evaluating the effect of a lower PLQY. (**a**) Excitation-dependence of the detected photons per pulse. (**b**) Excitation-dependence of the intensity squeezing on two detectors (solid line) and infinite detectors (upper limit of shaded area). **c,** Intensity squeezing as a function of detected photons per pulse on two detectors (solid line) and infinite detectors (upper limit of shaded area).

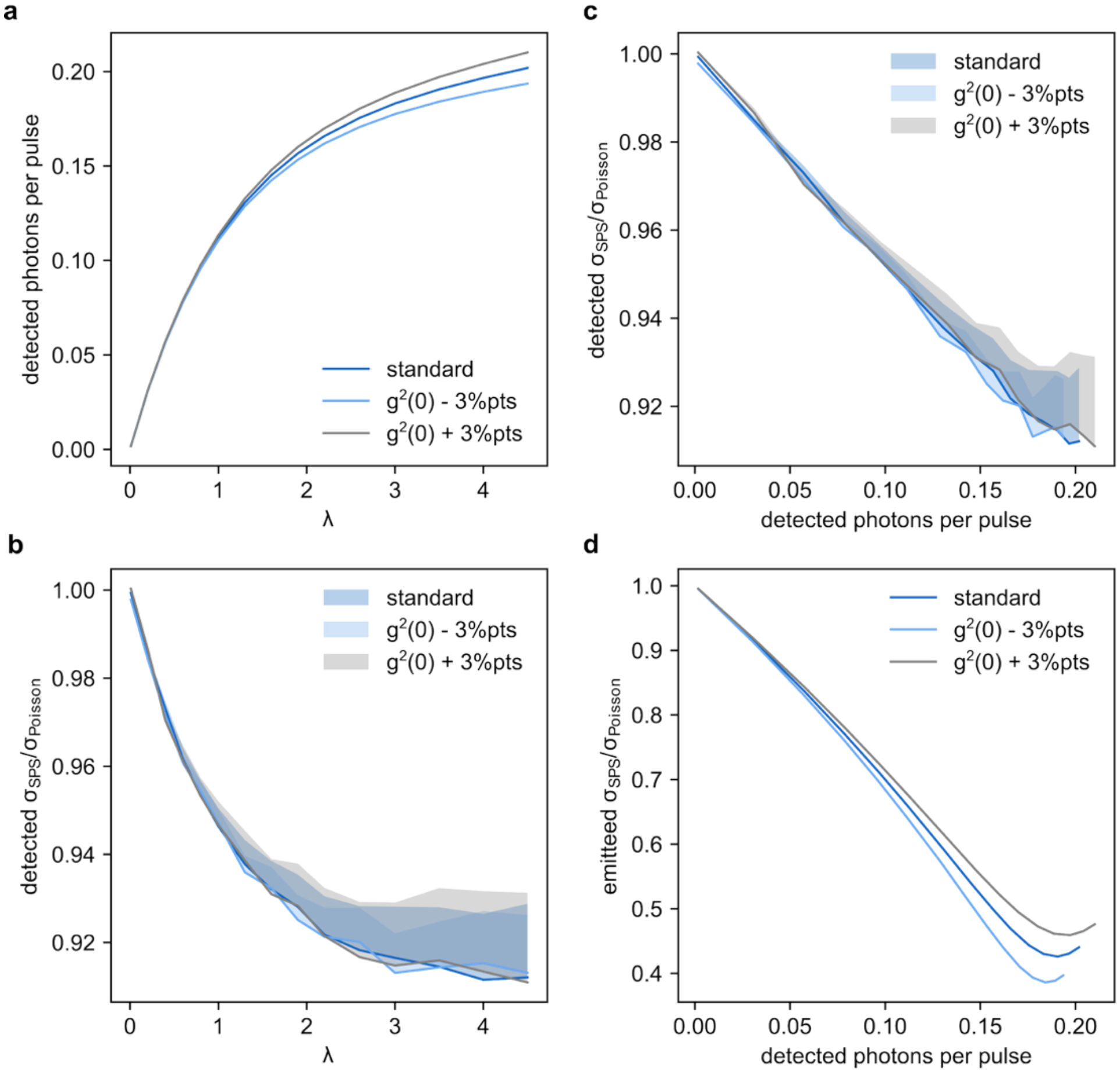

**Supplementary Figure 8.** Monte Carlo simulations evaluating the effect of a higher and lower single-photon purity. (**a**) Excitation-dependence of the detected photons per pulse. (**b**) Excitation-dependence of the detected intensity squeezing on two detectors (solid line) and infinite detectors (upper limit of shaded area). (**c**) detected intensity squeezing as a function of detected photons per pulse on two detectors (solid line) and infinite detectors (upper limit of shaded area). (**d**) Intensity squeezing in emission as a function of the detected photons per pulse, assuming infinite detectors.

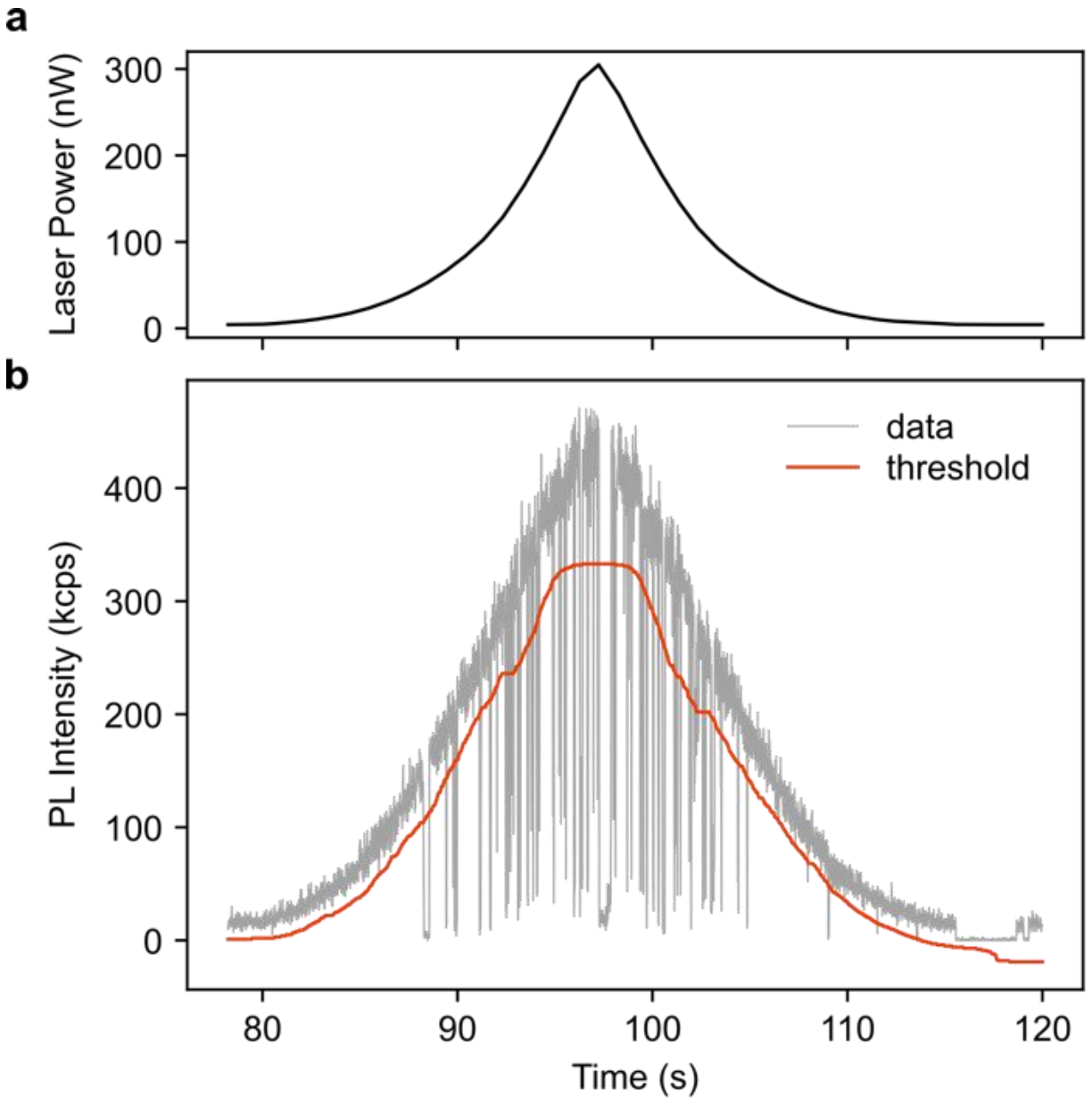

**Supplementary Figure 9.** Classification of ON and OFF states for the power sweep in Fig 3e. (**a**) Evolution of the laser power reflected off a glass window in the excitation path during the power sweep. (**b**) Measured PL intensity (1 ms bin width) on the APDs during the power sweep (grey) and threshold (red) for the classification as ON and OFF. The threshold lies 20 kcps below the median-filtered (1 second window) PL intensity.

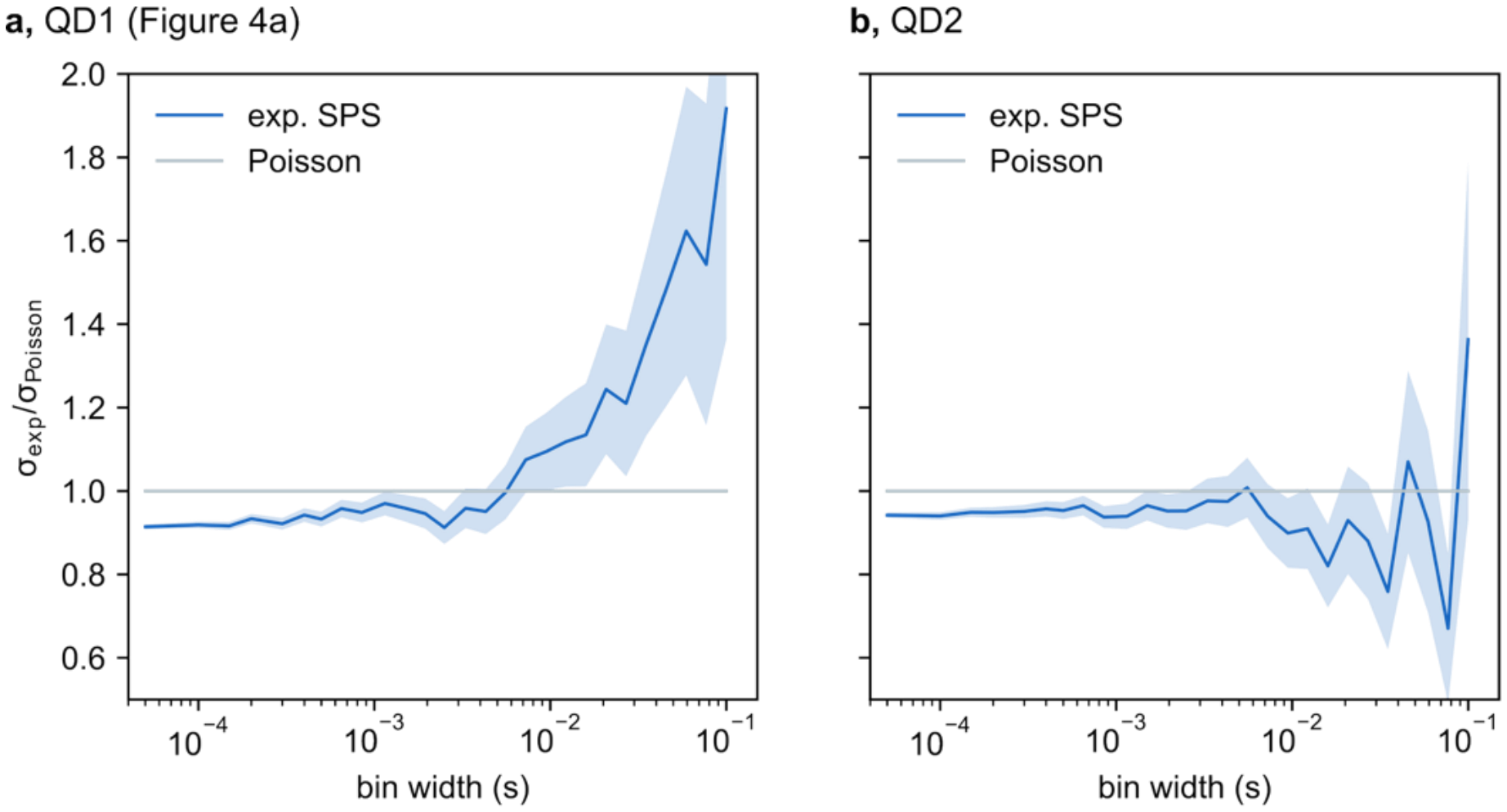

**Supplementary Figure 10.** Intensity squeezing as a function of the bin width (blue line) for the intensity trace displayed in Fig. 4a (**a**), for another QD (**b**), and comparison to a Poissonian source of the same intensity (grey line). The shaded, blue area represents the 95% confidence interval.

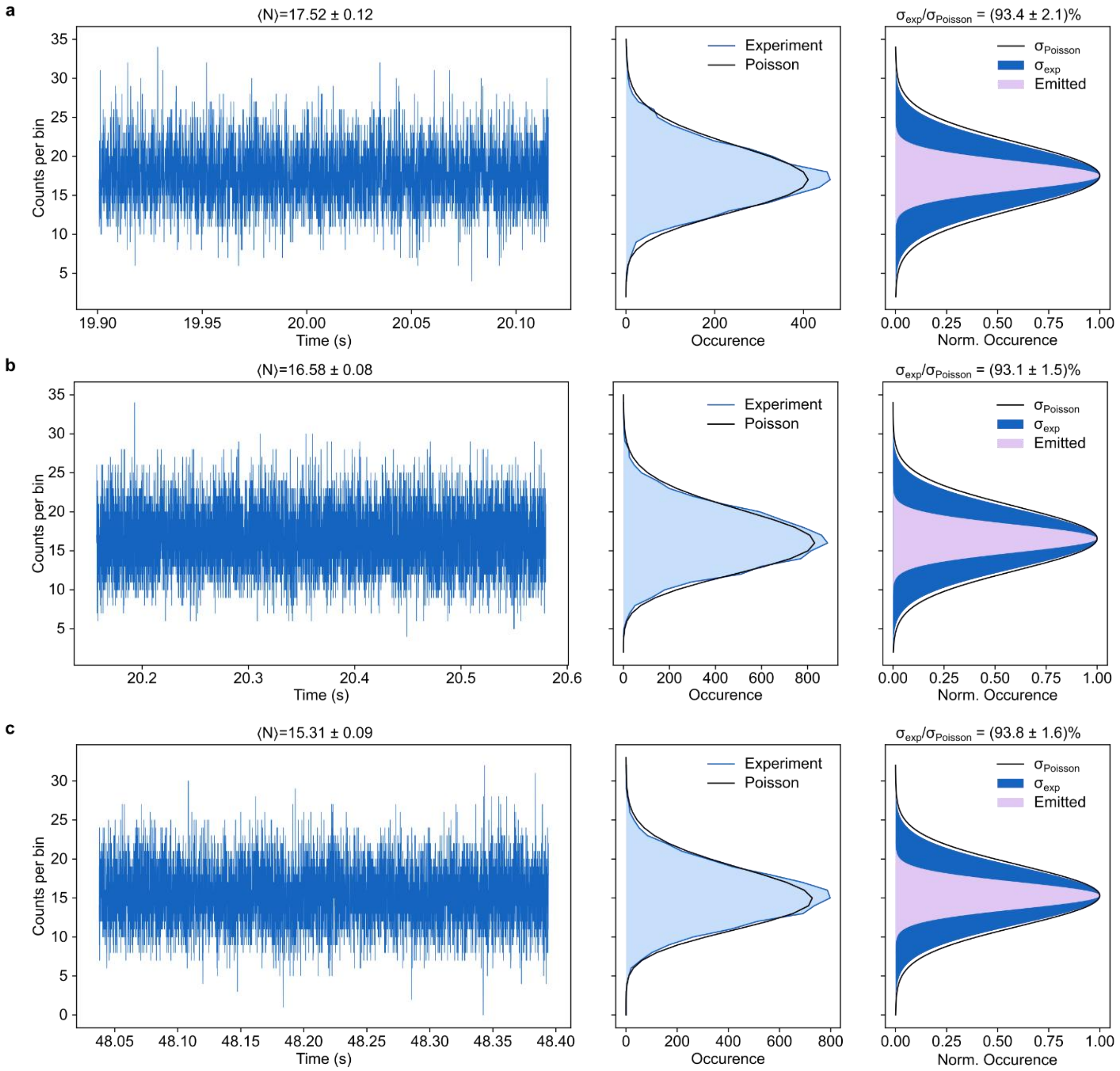

**Supplementary Figure 11.** Further examples of intensity squeezing. (**a**) Intensity trace (left), histogram (center), and associated normal distributions for a QD excited at a laser repetition rate of 2.5 MHz. (**b**) Intensity trace (left), histogram (center), and associated normal distributions for a QD excited at a laser repetition rate of 2.5 MHz. (**c**) Intensity trace (left), histogram (center), and associated normal distributions for a QD excited at a laser repetition rate of 2.5 MHz.

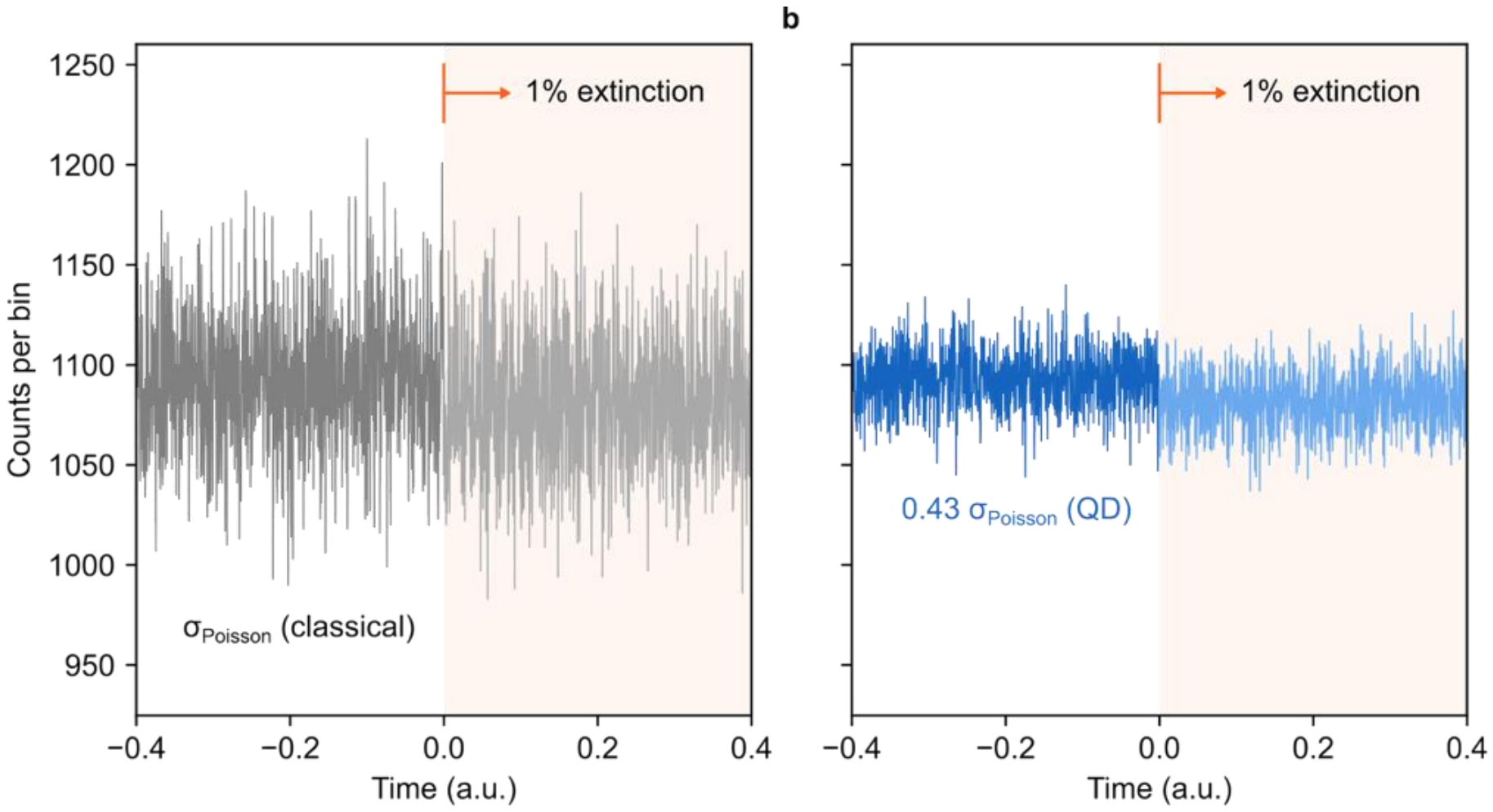

**Supplementary Figure 12.** Monte Carlo simulations of an extinction measurement to highlight the effect of intensity squeezing. (**a**) Poissonian source. (**b**) Perovskite QD source with a noise squeezed to 43% of shot noise.

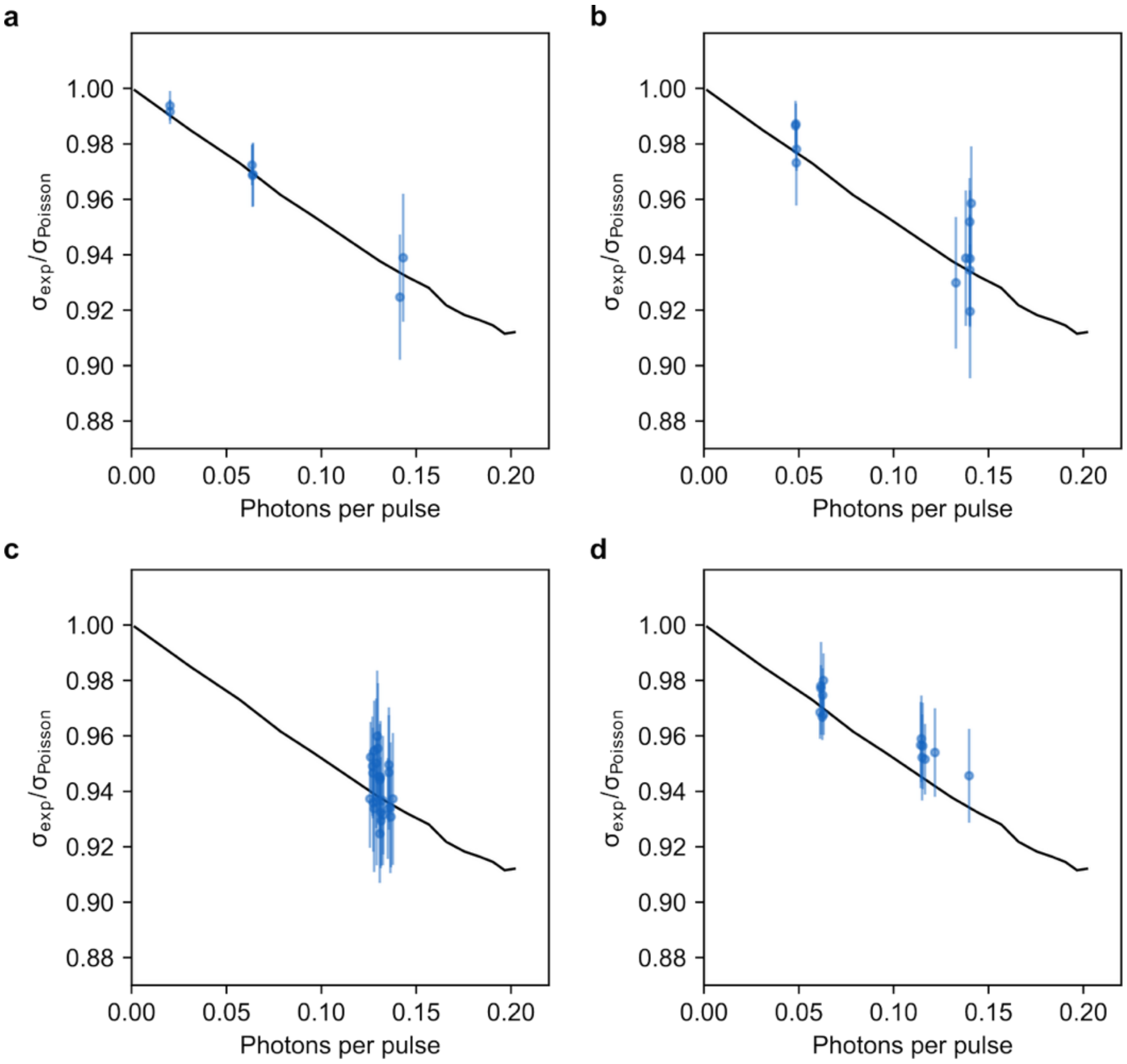

**Supplementary Figure 13.** Relative noise level $\sigma_{exp}/\sigma_{Poisson}$ as a function of the detected photons per pulse for further QDs obtained from power-dependent measurements at a repetition rate of 2.5 MHz. The solid black lines represent the digital twin. Error bars indicate 95% confidence intervals.

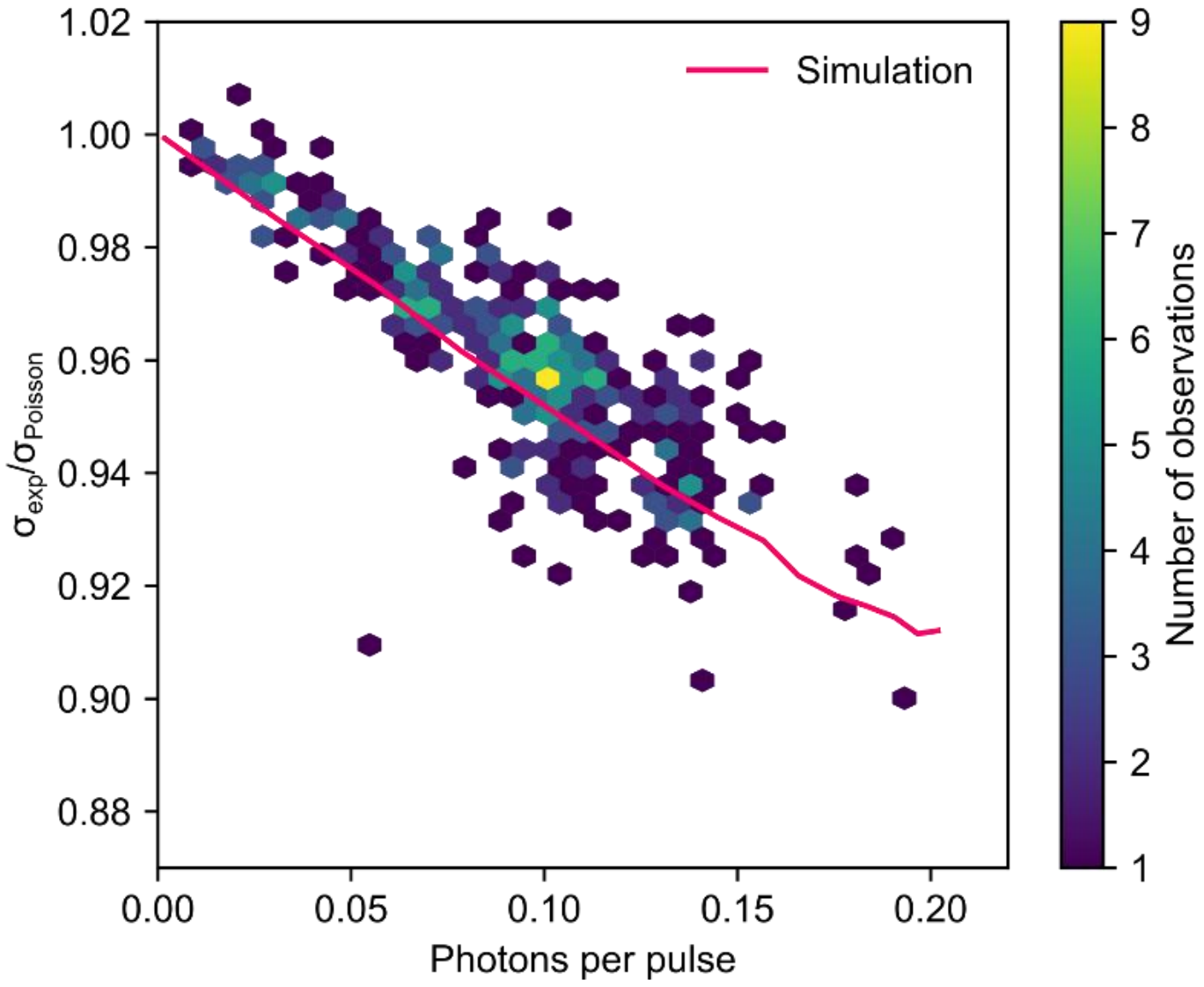

**Supplementary Figure 14.** Aggregated power-dependent intensity noise from >20 individual QDs (color) and comparison to simulations (line).

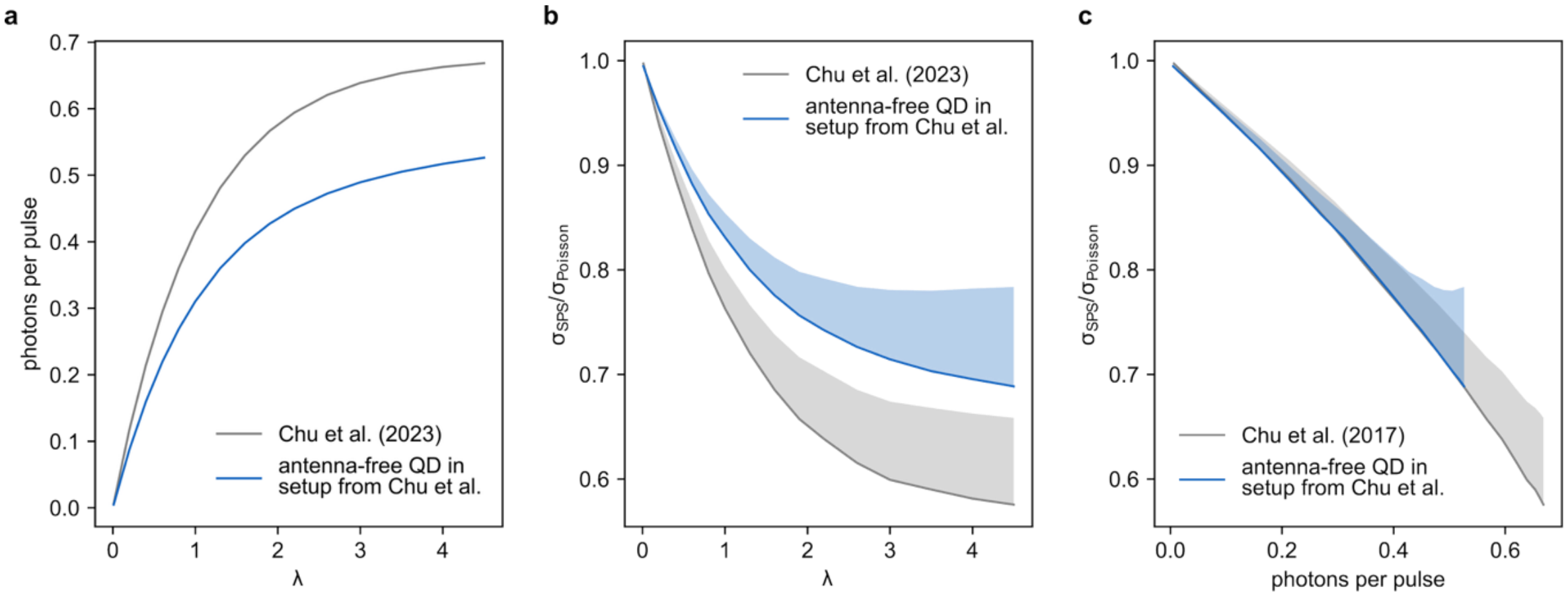

**Supplementary Figure 15.** Monte Carlo simulations evaluating the effect of an improved setup efficiency (Supplementary Table 4) and comparison to Chu et al.[6] (**a**) Excitation-dependence of the detected photons per pulse. (**b**) Excitation-dependence of the intensity squeezing on two detectors (solid line) and infinite detectors (upper limit of shaded area). (**c**) Intensity squeezing as a function of detected photons per pulse on two detectors (solid line) and infinite detectors (upper limit of shaded area).

**References.**